\RequirePackage{fix-cm}
\documentclass[preprint,11pt]{elsarticle}
\usepackage{fontspec}
\usepackage[margin=1.5cm]{geometry}
\usepackage{amsmath,graphicx,booktabs,array,xcolor}
\usepackage{placeins,float}
\definecolor{linkblue}{RGB}{0,82,155}
\usepackage[colorlinks=true,linkcolor=linkblue,citecolor=linkblue,urlcolor=linkblue]{hyperref}
\bibpunct{\textcolor{linkblue}{[}}{\textcolor{linkblue}{]}}{\textcolor{linkblue}{,}}{n}{}{,}
\newcommand{\figref}[2][]{\hyperref[#2]{Fig.~\ref*{#2}#1}}
\newcommand{\tabref}[1]{\hyperref[#1]{Table~\ref*{#1}}}
\newcommand{\secref}[1]{\hyperref[#1]{Section~\ref*{#1}}}
\newcommand{\eqrefc}[1]{\hyperref[#1]{Eq.~\ref*{#1}}}
\journal{Applied Energy}
\nopreprintlinetrue
\makeatletter
\let\ps@pprintTitle\ps@empty
\long\def\@makecaption#1#2{\vskip\abovecaptionskip\footnotesize\sbox\@tempboxa{#1: #2}%
  \ifdim \wd\@tempboxa >\hsize #1: #2\par\else\global\@minipagefalse\hb@xt@\hsize{\box\@tempboxa\hfil}\fi
  \vskip\belowcaptionskip}
\makeatother
\makeatletter
\renewcommand\subsubsection{\@startsection{subsubsection}{3}{\parindent}%
           {12\p@ \@plus 6\p@ \@minus 3\p@}%
           {\p@}%
           {\normalfont\normalsize\itshape}}
\makeatother
\graphicspath{{figures/}}
\AddToHook{env/figure/begin}{\setlength{\abovecaptionskip}{4pt}}

\begin{document}
\begin{frontmatter}
\title{A mathematical framework for improving first-year electricity delivery during onshore wind repowering}

\author[uw]{Fawei He}
\author[uw]{Zikang Yao\corref{cor1}}
\ead{z24yao@uwaterloo.ca}
\cortext[cor1]{Corresponding author.}
\affiliation[uw]{organization={Mechanical and Mechatronics Engineering, University of Waterloo},
            addressline={\\200 University Avenue West},
            city={Waterloo},
            statesep={}, state={Ontario},
            postcode={N2L~3G1},
            country={Canada.}}

\begin{abstract}
Evaluating and improving first-year electricity delivery during onshore wind repowering is challenging because future grid access remains uncertain and monthly generation records alone cannot establish what alternative operating decisions would have delivered. This study develops a mathematical framework combining a wind-adjusted energy balance, an hourly commissioning model and minimax regret optimization. Using monthly generation records and hourly wind data for 28 Danish repowering projects, the analysis quantifies first-year losses and potential gains. The framework minimizes worst-case regret in retirement scheduling under uncertain grid access and establishes sharp bounds on differences in electricity delivery between competing export capacity allocations without hourly generation measurements. The results show that reserving a single backup retirement date per farm in advance captured over 90\% of the simulated energy gains from fully flexible scheduling. With connection dates set, the framework identifies priority sites by normalizing early generation against nearby turbines. Allocating the same additional export capacity to the three identified farms more than doubled the simulated gain compared with prioritizing the largest farms. Furthermore, balancing the risks of premature and delayed capacity allocation yielded a common seasonal schedule that increased the simulated six-month gain by 6.5\% (1.39~GWh) over a constant allocation of equal average capacity. In the reference simulation, extending turbine operation without delaying grid connection and optimizing export capacity allocation increased first-year electricity delivery by 3.42\% (27.90~GWh) over metered output. The proposed mathematical framework helps wind farm developers and grid operators align turbine replacement with grid access.
\end{abstract}

\end{frontmatter}

\section{Introduction}

Repowering onshore wind farms offers an opportunity to expand renewable electricity generation without developing new sites. By replacing older turbines with larger machines, repowering can substantially increase installed capacity and annual energy production (AEP) while taking advantage of well-characterized wind resources and existing infrastructure, including access roads and grid connections~\cite{desimon2022,muehlbauer2026}. This opportunity is becoming increasingly important as more wind turbines in Europe and the United States approach or exceed their expected service life of 20--25 years~\cite{ziegler2018,ahmed2024,rand2026}. However, the transition between turbine fleets can interrupt electricity generation for months. At the Spiesheim wind farm in Germany, for example, approximately 15 months elapsed between the shutdown of five existing turbines and the commissioning of a single replacement turbine~\cite{juwispiesheim}. An assessment beginning at commissioning can therefore overlook the entire first year of the transition. A key challenge is to increase electricity delivery during this period by coordinating turbine retirement, grid connection, and export capacity.

The timing of turbine retirement involves a trade-off between preserving generation from the existing fleet and bringing replacements online sooner. At some Danish sites, the old turbines must be removed by the time their replacements enter service~\cite{hanstholmplan,skodseplan}, so extending operation can delay connection if too little time remains for dismantling. The electricity preserved during an extension depends on the capacity of the retiring fleet and the prevailing winds. Danish onshore wind farms, for example, typically generate less from May through August than in autumn and winter~\cite{jorgensen2025}. The benefit of earlier connection, in turn, depends on what the replacements can deliver in the time gained. As turbines are often connected and commissioned in stages, only a fraction of the new capacity may be available initially. Across 68 Australian onshore wind projects, a median of three months elapsed between first supply and project completion, generally defined as the point at which available capacity first exceeded 80\% of installed capacity~\cite{clapin2024}. Early shortfalls are also evident in annual records. Among 917 onshore wind farms in the United States, generation per installed megawatt was approximately 8--9\% lower in the first year of operation than in the second after accounting for wind conditions and curtailment~\cite{hamilton2020}. In repowering, earlier connection can therefore reduce the net energy gain if the extra electricity delivered by the replacements falls short of the generation lost through earlier retirement.

Even when all replacement turbines are ready to operate, the grid may limit how much of their output can be delivered. During commissioning at the 336~MW Dundonnell Wind Farm in Australia, all 80 turbines were cleared to operate under a temporary combined limit of 150~MW. Although this was less than half the installed capacity, the developer estimated that the farm could still deliver about two-thirds of its unrestricted energy production under median wind conditions~\cite{tilt2020dundonnell}. Wind farms often operate below rated power, so the energy lost depends on how long and by how much available power exceeds the limit~\cite{newbery2026}. During repowering, a limit that accommodates the first few turbines can become restrictive as more units enter service or seasonal winds strengthen. Consequently, the same increase in export capacity can yield substantially different energy gains across wind farms and seasons. Weak winds or incomplete commissioning may leave export capacity unused at one farm, while another with similarly low average output may reach its export limit during periods of strong winds.

Research on wind farm repowering has largely focused on its long-term energy and economic benefits~\cite{ahmed2024,ramirez2022eol}. For example, studies of the La Plata wind farm in Spain and two wind farms in southern Denmark compared expected AEP and economic performance across repowering schemes~\cite{gil2024,pal2025}. Assessments of the transition itself have mainly quantified the economic value of forgone generation. In Denmark, Kitzing et al.~\cite{kitzing2020} estimated the cost of early retirement from each turbine's historical average annual output and remaining expected service life. An assessment of the Malpica wind farm in Spain accounted for revenue lost during dismantling and construction~\cite{villena2018}, while a study of a coastal wind farm assumed three months of lost production for partial repowering and one year for full replacement~\cite{norton2026}. However, estimates of the cost or duration of lost production alone reveal little about how electricity delivery evolves as the new turbines enter service. Assessing this transition requires two benchmarks that cannot be observed directly. The first is the electricity the retired turbines would have supplied had they remained in service. Even after offsetting this loss, the replacements may still fall short of the second benchmark, their expected output at maturity under the same wind conditions. Few studies have examined how losses accumulate during repowering or why recovery times differ across wind farms. It also remains unclear whether shortfalls persist after recovery and whether they are concentrated at a few farms.

Understanding when generation losses arise can also guide the timing of turbine retirement. Research on repowering schedules has examined the financial benefits of coordinating turbine replacement across years~\cite{wang2026}. Within a given year, however, operators must decide how long existing turbines can remain in service during construction. At Tararua in New Zealand, the proposed schedule would keep existing turbines operating wherever possible until their electrical capacity was needed to commission the replacements~\cite{tararua2024}. Less is known about how the grid access date and export limit affect the optimal retirement date. When dismantling must be scheduled before these conditions are confirmed, it is also unclear whether reserving a single backup date can preserve most of the gains from fully flexible scheduling.

Once the retirement schedule is established, further gains in electricity delivery may depend on how additional export capacity is distributed across wind farms and over time. Flexible connection agreements allow grid operators to adjust export limits as network conditions change~\cite{romeo2025}, and simulations of photovoltaic curtailment in an urban distribution network have shown that the way generators share available capacity can affect their combined electricity production~\cite{desanti2025}. In wind farm repowering, effective allocation therefore requires an estimate of how much additional electricity each farm could deliver under a higher export limit. Allocating additional capacity too early risks leaving it underutilized during commissioning, whereas reserving too much for later periods can restrict generation at wind farms already operating at their export limits. Evaluating alternative allocations can be difficult even in hindsight because generation meters record only the electricity delivered under the prevailing limit. Previous studies have estimated available wind power from turbine operating records and control commands~\cite{wangwang2027} or reconstructed hourly generation from reanalysis winds, regional generation and monthly farm totals~\cite{simley2024}. During repowering, however, different hourly generation profiles can reproduce the same monthly totals while yielding different estimates of the benefits of additional export capacity. Such differences can even reverse the ranking of competing allocations. It therefore remains unclear how reliably early operating records can guide the allocation of temporary export capacity across wind farms and seasons, and how tightly subsequent monthly readings and wind data can bound the difference in electricity delivery between alternative allocations.

To address these challenges, this study draws on monthly generation records and hourly wind data for 28 Danish repowering projects to develop and evaluate a mathematical framework for improving first-year electricity delivery. To assess the performance of replacement turbines shortly after grid connection, the study uses a separate comparison group of 56 Danish wind farms where new connections involved no turbine retirements. Counterfactual simulations quantify the potential gains in first-year electricity delivery. The framework comprises three components.
\begin{enumerate}[(1)]
\item A wind-adjusted energy balance distinguishes losses incurred while awaiting grid connection from shortfalls arising afterward. Separate generation benchmarks for the two fleets establish when retirement losses are offset and whether generation shortfalls persist after recovery.
\item An hourly commissioning model weighs the generation preserved by delaying retirement against any reduction in electricity delivery from the replacements. This comparison establishes the minimum export capacity at which the planned schedule matches or outperforms every feasible delay. Under uncertain grid access conditions, a minimax regret criterion guides the selection of a single backup retirement date per farm.
\item Early generation relative to nearby turbines guides the spatial allocation of additional export capacity, while the same minimax regret criterion governs its allocation over time. Comparing competing allocations over shared hourly profiles of recoverable power yields sharp bounds on their differences in electricity delivery without requiring hourly generation measurements.
\end{enumerate}

\begin{samepage}
\secref{sec:projects} describes the wind farms and operating records. \secref{sec:net} examines first-year energy balances and recovery. Building on this analysis, \secref{sec:handover} evaluates retirement schedules under uncertain grid conditions. \secref{sec:exportallocation} then examines capacity allocation across farms and seasons and the combined gains from extended turbine operation and additional export capacity. \secref{sec:conclusions} summarizes the findings.\par
\end{samepage}

\section{Wind farm repowering in Denmark}
\label{sec:projects}

This study combines turbine connection and disconnection dates from the Danish Energy Agency's register with monthly generation records. The dates establish daily changes in grid-connected capacity, while the meters record the electricity supplied by each fleet.

\subsection{Wind farm characteristics}
\label{sec:cohorts}
\label{sec:layouts}

The study covers 421 new turbines at 84 Danish onshore wind farms (\figref[a]{fig:sites}). At 28 repowering sites, 154 turbines with a combined capacity of 500.1~MW were connected between April 2012 and February 2018, replacing 174 turbines totaling 113.2~MW. The remaining 56 wind farms had no associated turbine retirements and provide a comparison for early generation after grid connection. The project inventory compiled by Kitzing et al. identifies the turbines whose removal was required for each repowering project~\cite{kitzing2020}. Local noise restrictions could necessitate the removal of turbines outside the new layout, with distances to the nearest replacement reaching 4.62~km.

Turbine identifiers link the project inventory to the Danish Energy Agency's January 2022 register and monthly generation records for 2002--2020~\cite{ensdata,ensmonthly}. The registered disconnection date defines turbine retirement. Of the 36 repowering projects, 30 had complete generation records for the old fleet during the 24 full months preceding the first retirement, all operating turbines during the handover, and the new fleet during the 24 full months following final connection. Two projects were subsequently excluded because of shared metering with turbines outside the project or post-disconnection readings exceeding the monthly tolerance of 50~kWh per turbine. Of the 58 potential comparison farms, 56 had at least two turbines, no more than 365 days between first and last connection, and 24 complete months of generation records following final connection in 2012--2018.

\begin{figure}[H]
\centering
\includegraphics[trim=0bp 5bp 0bp 11bp,clip,width=.87\linewidth]{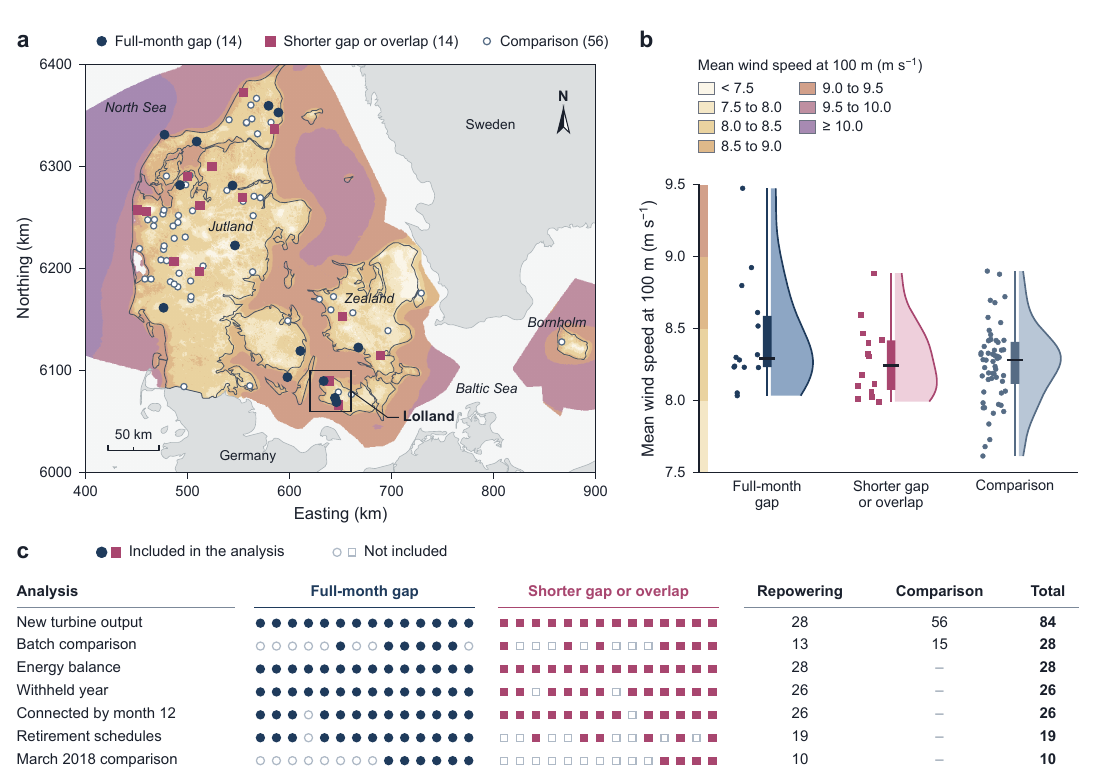}
\caption{Danish wind farms. (a) Sites and mean wind speed at 100~m (Global Wind Atlas~\cite{gwadata,davis2023}, boundaries from Natural Earth~\cite{naturalearth}). (b) Wind speeds by group. Boxes, ticks and whiskers show interquartile ranges, medians and full ranges. (c) Projects included in each analysis.}
\label{fig:sites}
\end{figure}

\hyperref[fig:sites]{Figure~\ref*{fig:sites}a} distinguishes the 14 repowering sites with at least one full calendar month between the last retirement and the first connection (filled circles) from the seven with shorter gaps and seven with overlapping fleets (squares). Open circles denote the comparison farms. Despite geographical variations in mean wind speed at 100~m, indicated by the map shading, the three groups exhibit overlapping wind speed distributions and similar medians (8.24--8.29~m\,s\(^{-1}\), \figref[b]{fig:sites}). \hyperref[fig:sites]{Figure~\ref*{fig:sites}c} summarizes the coverage of each analysis, with each column representing a repowering project and filled symbols indicating its inclusion. All 28 repowering projects contribute to the energy balance.

\tabref{tab:sample} compares turbine characteristics and connection schedules across the 84 wind farms. Although the two repowering groups installed similar amounts of new capacity, the group with at least one full month of closure retired more than twice as much capacity in total (76.3 versus 36.9~MW). Its median ratio of new to old capacity was consequently lower (4.8 versus 7.6). For the comparison of staged connections, turbines first connected within the same calendar month form a batch. The 29 farms with multiple batches comprised 14 repowering sites and 15 comparison farms. Comparable records for the first and last batches were available at 13 of the repowering sites and all 15 comparison farms.

\begin{table}[H]
\centering
\caption{Characteristics of the Danish wind farms.}
\label{tab:sample}
\footnotesize
\renewcommand{\arraystretch}{1.14}
\setlength{\tabcolsep}{3pt}
\begin{tabular*}{\linewidth}{@{\extracolsep{\fill}}lrrrr@{}}
\toprule
& \multicolumn{2}{c}{Repowering} & \multicolumn{2}{c}{No attributed retirements}\\
\cmidrule(lr){2-3}\cmidrule(l){4-5}
& \shortstack[r]{Gap of at least\\one full month} & \shortstack[r]{Shorter gap\\or overlap} & \shortstack[r]{No nearby\\turbine} & \shortstack[r]{Nearby turbine\\present}\\
\midrule
Projects & 14 & 14 & 50 & 6\\
Retired turbines & 117 & 57 & -- & --\\
New turbines & 80 & 74 & 228 & 39\\
\addlinespace[3pt]
Old capacity (MW) & 2.8 (1.4, 5.4) & 1.9 (0.8, 2.9) & -- & --\\
New capacity (MW) & 10.8 (9.9, 25.6) & 16.1 (10.8, 19.4) & 12.0 (7.2, 16.5) & 18.2 (14.4, 20.8)\\
New turbine rating (MW) & 3.33 (3.05, 3.60) & 3.25 (3.00, 3.45) & 3.00 (2.30, 3.28) & 3.53 (3.17, 3.60)\\
New capacity / old capacity & 4.8 (3.1, 5.1) & 7.6 (5.3, 20.2) & -- & --\\
\addlinespace[3pt]
First retirement to first connection (d) & 88.5 (76, 110) & 30 (\(-\)34, 44) & -- & --\\
Last retirement to first connection (d) & 80 (63, 104) & \(-\)3.5 (\(-\)37, 32) & -- & --\\
Whole days between fleets & 79 (62, 103) & 1 (0, 31) & -- & --\\
\addlinespace[3pt]
Distance to nearest new turbine (m) & 173 (128, 314) & 258 (141, 1030) & -- & --\\
Old turbines within \(4H\) & 99/117 & 37/57 & -- & --\\
Projects with at least half of old units within \(4H\) & 12/14 & 8/14 & -- & --\\
\addlinespace[3pt]
Projects with multiple batches & 7 & 7 & 12 & 3\\
Projects in both batch comparisons & 6 & 7 & 12 & 3\\
\bottomrule
\end{tabular*}
\par\vspace{3pt}\begin{minipage}{\linewidth}\footnotesize
Values are counts or medians (25th and 75th percentiles). \(H\) is the tip height of the nearest new turbine. Nearby turbines are onshore units of at least 100~kW within \(4H\) of a new position, connected at least one year before the first new turbine and still in service on that date.
\end{minipage}
\end{table}

\begin{figure}[!htbp]
\centering
\includegraphics[trim=0bp 4bp 0bp 0bp,clip,width=\linewidth]{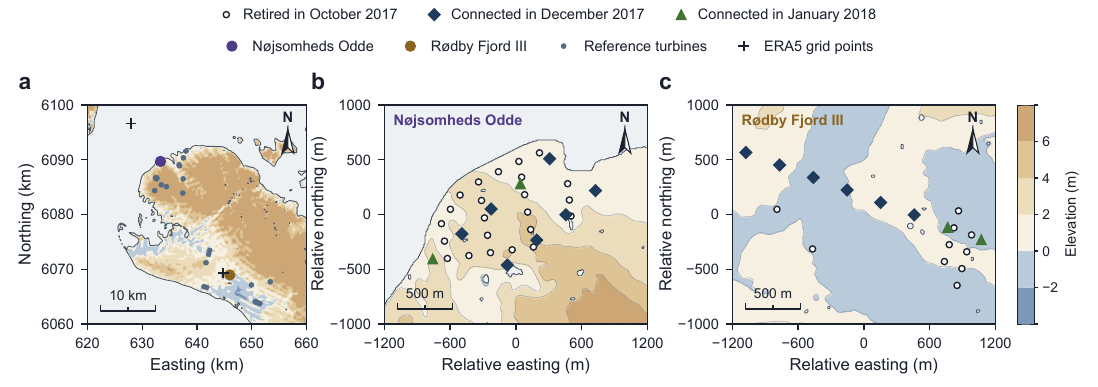}
\caption{Wind farms on western Lolland. (a) Reference turbines and ERA5 grid points. (b) N\o{}jsomheds Odde and (c) R\o{}dby Fjord III at the same scale~\cite{kitzing2020}. Terrain and water masks adapted from EcoDes-DK15~\cite{ecodesdata,ecodes} under \href{https://creativecommons.org/licenses/by/4.0/}{CC BY 4.0}.}
\label{fig:layouts}
\end{figure}

N\o{}jsomheds Odde and R\o{}dby Fjord III lie 24.3~km apart on western Lolland (highlighted in \figref[a]{fig:sites}). Both retired their existing turbines in October 2017 and connected their replacements in December 2017 and January 2018. \hyperref[fig:layouts]{Figure~\ref*{fig:layouts}a} shows the reference turbines (blue dots) and grid points (crosses) from the fifth-generation global reanalysis (ERA5) produced by the European Centre for Medium-Range Weather Forecasts. \hyperref[fig:layouts]{Figures~\ref*{fig:layouts}b and~\ref*{fig:layouts}c} compare the turbine layouts at the same scale. Open circles represent retired turbines, and diamonds and triangles distinguish the December and January connections, respectively. At N\o{}jsomheds Odde, 22 of the 23 retired turbines stood within twice the tip height of a replacement turbine (\(2H=300\)~m), compared with five of ten at R\o{}dby Fjord III.

As shown in \tabref{tab:lolland}, both projects replaced their existing fleets with fewer, taller turbines with more than twice the original rotor diameter. The new fleets differed by only one 3.6~MW Vestas V117 turbine, with nine at N\o{}jsomheds Odde and eight at R\o{}dby Fjord III. Despite these similarities, N\o{}jsomheds Odde retired nearly four times as much generating capacity as R\o{}dby Fjord III (23 versus 6~MW).

\begin{table}[!htbp]
\centering
\caption{Turbine characteristics before and after repowering.}
\label{tab:lolland}
\footnotesize
\renewcommand{\arraystretch}{1.14}
\setlength{\tabcolsep}{3pt}
\begin{tabular*}{\linewidth}{@{\extracolsep{\fill}}lrrrr@{}}
\toprule
& \multicolumn{2}{c}{N\o{}jsomheds Odde} & \multicolumn{2}{c}{R\o{}dby Fjord III}\\
\cmidrule(lr){2-3}\cmidrule(l){4-5}
& Retired & New & Retired & New\\
\midrule
Number of turbines & 23 & 9 & 10 & 8\\
Rated power per turbine (MW) & 1.0 & 3.6 & 0.6 & 3.6\\
Installed capacity (MW) & 23.0 & 32.4 & 6.0 & 28.8\\
Hub height (m) & 50.0 & 91.5 & 33.4--45.0 & 91.5\\
Rotor diameter (m) & 54.0--54.2 & 117.0 & 43.0--44.0 & 117.0\\
Median nearest-neighbor distance (m) & 161 & 351 & 160 & 327\\
Year of first grid connection & 1998--2000 & 2017--2018 & 1996--1998 & 2017--2018\\
Age at retirement (years) & 17.4--18.8 & -- & 19.6--21.1 & --\\
\bottomrule
\end{tabular*}
\end{table}

\FloatBarrier

\subsection{Operating conditions}
\label{sec:records}
\label{sec:era5}

Under Danish law, the registered grid connection date marks the first supply of electricity to the public grid~\cite{ve2018}. A turbine's first monthly reading covers the period from that date through month end. At both Lolland farms, January 2018 was the first full month for the December batch and February the first with both batches connected. First supply preceded full commissioning at N\o{}jsomheds Odde, where the last turbine connected on January 18 but the developer reported commissioning in February~\cite{eeodde2018}. The Danish Energy Agency reports generation in kWh per turbine, dividing shared meter totals equally among the turbines covered~\cite{ensdata}. At nine sites, groups of old turbines had identical positive readings for an entire calendar year. Each group is kept intact to preserve its metered total.

Differences in wind conditions can also obscure changes in turbine performance. At both ERA5 grid points on Lolland (\figref[a]{fig:layouts}), mean wind speed at 100~m rose from about 8~m\,s\(^{-1}\) in February 2018 to over 10~m\,s\(^{-1}\) a year later, favoring the later month in a direct comparison. To account for local wind conditions, the analysis uses generation from nearby onshore turbines outside the project inventory. Eligible turbines were listed as active in the January 2022 register, had ratings of at least 500~kW and recorded positive generation throughout the selection period. Among turbines with identical normalized baseline profiles, only the nearest was retained. Hourly ERA5 wind speeds at 100~m, accessed through Open-Meteo, provide an independent regional reference~\cite{hersbach2020,openmeteo}. For each fleet, the analysis uses the grid point nearest its median position in all years, without elevation adjustment.

Ten repowering farms and eight comparison farms connected their last turbines in the 60 days ending February 20, 2018, the day before the Danish onshore wind premium expired~\cite{ministry2018}. This date serves as the connection deadline in the scheduling scenarios. March 2018 was the first full calendar month in which all 54 replacement turbines across the ten repowering farms were connected.

\subsection{Evolution of grid-connected capacity}
\label{sec:sequences}

Grid-connected capacity can remain below the original fleet rating for months even when the existing and replacement fleets overlap. At R\o{}dby Fjord, a separate project from R\o{}dby Fjord III, retirements began in June 2015. The first replacement connected in July 2016, more than a year later but still 23 days before the last retirement. The first accounting year therefore begins in the calendar month of the first registered retirement at each farm. All schedules for a given farm are compared over the same twelve calendar months. At five farms, this excludes electricity supplied by replacement turbines before the start of that period. The analysis tracks recovery through a second year because the first replacements at Klim Fjordholme and R\o{}dby Fjord connected only in months 13 and 14, respectively.

The interval from the last retirement to the first connection in \tabref{tab:sample} is negative where the fleets overlap. Where a gap exists, the count of whole days without capacity excludes both dates. In \figref[a]{fig:registeredcapacity}, steps toward the centerline mark retirements and steps away mark connections. November 2017 was the only full month of closure at both Lolland farms, yet the brackets span 47 days at N\o{}jsomheds Odde and 69 at R\o{}dby Fjord III. During complete closure, the capacity deficit in megawatt-days (MW-days) equals the number of whole days without capacity multiplied by the original fleet rating. Despite its shorter closure, N\o{}jsomheds Odde therefore accumulated a larger deficit over this interval (\(47\times23=1{,}081\) versus \(69\times6=414\)~MW-days). Each diagonal in \figref[d]{fig:registeredcapacity} links combinations of closure duration and retired capacity with the same deficit. The median deficit across the 21 farms with a gap was 128~MW-days.

\looseness=-1 The first replacement connected on December 13 at N\o{}jsomheds Odde and on December 22 at R\o{}dby Fjord III. By December 31, the farms had connected 25.2 and 21.6~MW, respectively (dotted lines in \figref[b]{fig:registeredcapacity}). Yet six of the seven December connections at N\o{}jsomheds Odde fell in the last three days. Counting from each connection date gives 31 turbine-days at N\o{}jsomheds Odde and 30 at R\o{}dby Fjord III. With identical 3.6~MW turbines, the farms thus averaged nearly the same connected capacity in December (3.60 and 3.48~MW, dashed lines).

\begin{figure}[!htbp]
\centering
\includegraphics[trim=0bp 8bp 0bp 7bp,clip,width=.91\linewidth]{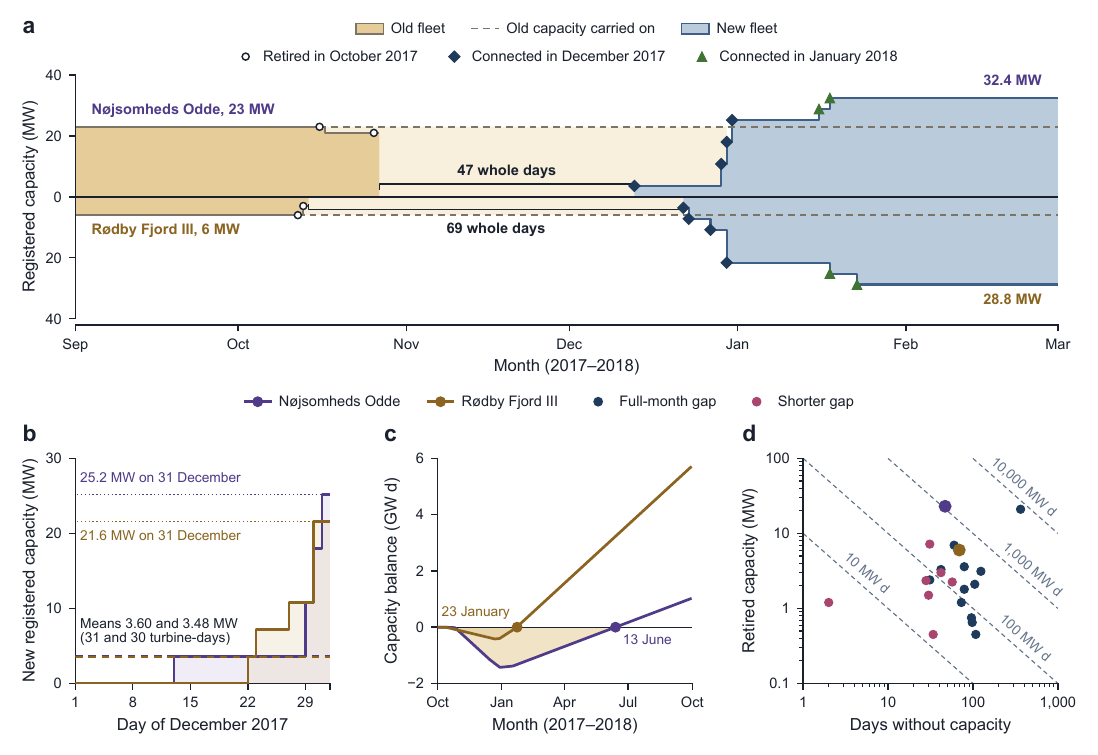}
\caption{Grid-connected capacity. (a) Daily capacity and original ratings (dashed) at N\o{}jsomheds Odde and R\o{}dby Fjord III. (b) December 2017 connections. (c) Cumulative balance in gigawatt-days and return to zero (circles). (d) Retired capacity and closure duration, extending to Klim Fjordholme (21~MW, 364 days).}
\label{fig:registeredcapacity}
\end{figure}

\hyperref[fig:registeredcapacity]{Figure~\ref*{fig:registeredcapacity}c} shows the cumulative difference between daily connected capacity and the original fleet rating from October 2017 through September 2018. Each curve continues to fall after first connection and turns upward when capacity exceeds the original rating. The deeper trough at N\o{}jsomheds Odde reflects its larger deficit. Its curve rises more slowly because the new fleet exceeded the original rating by only 9.4~MW, compared with 22.8~MW at R\o{}dby Fjord III. The balance returned to zero on January 23, 2018, at R\o{}dby Fjord III and on June 13 at N\o{}jsomheds Odde. These dates mark recovery in MW-days. Whether the farms had also recovered their energy losses depends on the prevailing winds and the output of both fleets.

\FloatBarrier

\section{Energy balance and recovery}
\label{sec:model}
\label{sec:net}
\label{sec:delivery}

{\spaceskip=3pt plus 1.5pt minus 1.6pt\relax In the first six months of the accounting year, the replacements at N\o{}jsomheds Odde generated more than twice as much electricity as those at R\o{}dby Fjord III. Yet only R\o{}dby Fjord III had offset its retirement losses. Two benchmarks explain the difference. The first estimates what the old turbines would have supplied had they remained in service. The second estimates what the replacements could have supplied at maturity under the same winds.\looseness=-1\par}

\subsection{Magnitude and seasonality of retirement losses}
\label{sec:legacy}
\label{sec:interval}

The monthly retirement loss is the difference between what the original fleet would have generated under the prevailing winds and what its remaining turbines supplied. Retirement losses can therefore continue to accrue after the first replacements enter service. Both Lolland farms were closed throughout November 2017. Adjusting their mean output over the four preceding Novembers for local winds raised the estimated loss from 4.74 to 4.98~GWh at N\o{}jsomheds Odde and from 1.12 to 1.28~GWh at R\o{}dby Fjord III.

At each of the 28 farms, the baseline covers the longest complete period of 24, 36 or 48 months immediately preceding the first retirement month \(r_p\). The 12 nearest eligible turbines 3--40~km from the replacements' mean position form the reference set \(\mathcal R_p\) for farm \(p\). All 314 distinct reference turbines had records through month 24 after final connection. Baseline daily means for calendar month \(k\) are \(\bar y^{\mathrm{old}}_{p,k}\) for the old fleet and \(\bar y_{j,k}\) for reference turbine \(j\). In study month \(m\), with calendar month \(k(m)\) and length \(D_m\) days, the local index \(J_{pm}\) is the median ratio of metered generation \(Y_{jm}\) to baseline generation \(D_m\bar y_{j,k(m)}\) across reference turbines. Assuming the same proportional change to the old fleet gives its expected generation under continued operation, \(B^{\mathrm{old}}_{pm}\),
\begin{equation}
 J_{pm}=\underset{j\in\mathcal R_p}{\operatorname{median}}
 \left(\frac{Y_{jm}}{D_m\bar y_{j,k(m)}}\right),
 \qquad
 B^{\mathrm{old}}_{pm}=D_m\bar y^{\mathrm{old}}_{p,k(m)}J_{pm}.
 \label{eq:oldgeneration}
\end{equation}
The index requires at least five positive reference readings per month and excludes zeros, which the old fleet's baseline retains. The monthly retirement loss is \(B^{\mathrm{old}}_{pm}-Y^{\mathrm{old}}_{pm}\), where \(Y^{\mathrm{old}}_{pm}\) is the metered generation of the remaining old turbines. At the estimated monthly mean rate, each full day of closure contributes \(B^{\mathrm{old}}_{pm}/D_m\).

At the 26 farms with four baseline years (\figref[c]{fig:sites}), the fourth year provides a test of estimates based on the first three. At N\o{}jsomheds Odde, the calendar estimates (white dashes) exceeded metered generation (shading) in January 2017 and fell short in June. The wind adjustment (purple circles) reduced both errors (\figref[a]{fig:legacyvalidation}).

\begin{figure}[H]
\centering
\includegraphics[trim=0bp 7bp 0bp 12bp,clip,width=.93\linewidth]{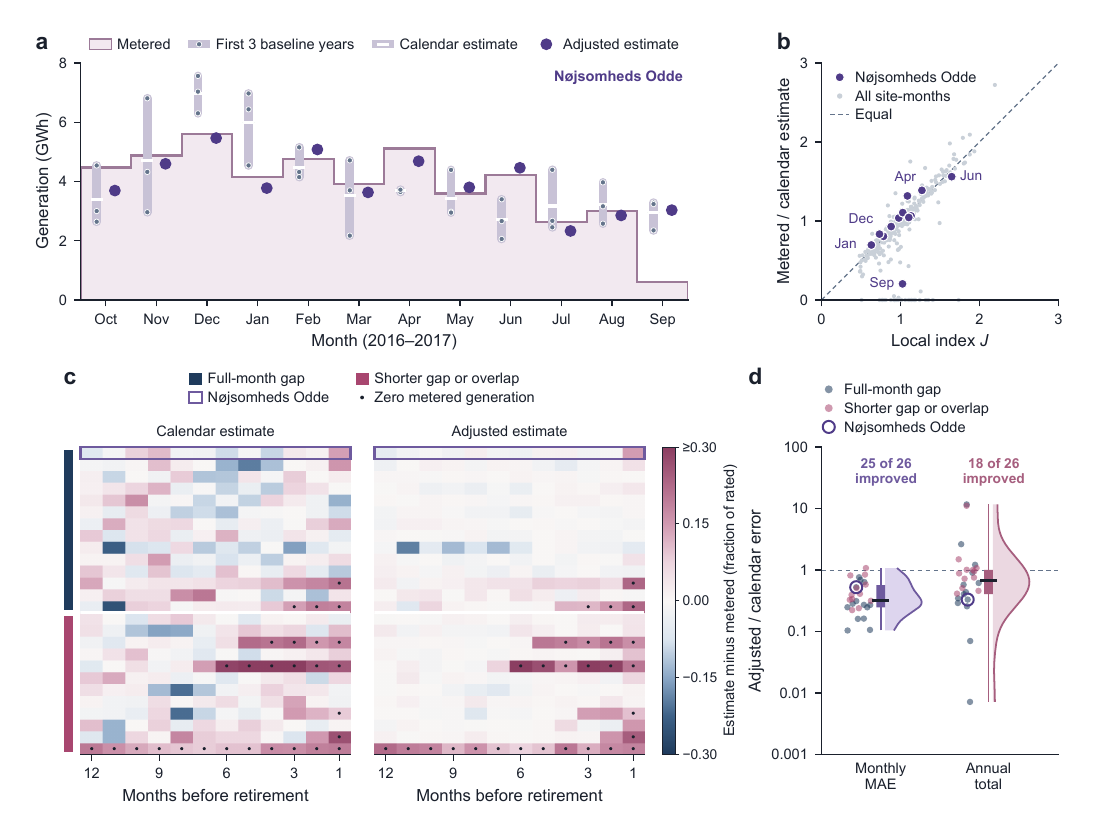}
\caption{Validation of pre-retirement generation estimates. (a) Monthly generation at N\o{}jsomheds Odde. (b) Metered generation relative to the calendar estimate versus the local index. (c) Monthly errors by farm. (d) Monthly MAE and absolute annual error relative to their unadjusted values.}
\label{fig:legacyvalidation}
\end{figure}

Across 284 site-months with positive generation, the ratio of metered generation to the calendar estimate tracked the local index (\(r=0.86\), \figref[b]{fig:legacyvalidation}). Monthly errors relative to generation at rated power are shown by farm in \figref[c]{fig:legacyvalidation}. Some large overestimates (red) coincided with zero readings near retirement (black dots). Excluding the final baseline year left the recovery month unchanged at all 26 farms. Wind adjustment reduced the mean absolute error (MAE) in monthly generation at 25 farms (points below unity in \figref[d]{fig:legacyvalidation}), lowering the median from 84.63 to 24.87~MWh. Absolute annual error fell at only 18 farms. Errors that cancel in annual totals can still affect estimates of the generation lost by retiring turbines in a particular month.

At both Lolland farms, more than half of the first-year retirement loss accrued in full months after the first grid connection. Complete closure accounted for only 8.63 of 47.64~GWh lost at N\o{}jsomheds Odde and 3.25 of 11.24~GWh at R\o{}dby Fjord III. For a given loss per retired MW, the loss per new MW rises in proportion to the ratio of retired to new capacity (\figref[a]{fig:retirementenergy}). The two farms had similar losses per retired MW, but this ratio was 71\% at N\o{}jsomheds Odde and 21\% at R\o{}dby Fjord III. Each new MW at N\o{}jsomheds Odde thus had to offset nearly four times as much generation (1.47 versus 0.39~GWh).

\looseness=-1 The value of extending operation also varies with the season. Across the 28 farms, median daily generation per retired MW ranged from 3.16~MWh in May to 7.26~MWh in December (monthly distributions in \figref[b]{fig:retirementenergy}). At every farm, estimated weekly generation was higher in winter (December--February, filled circles) than in summer (June--August, open circles), with a median winter-to-summer ratio of 1.93 (\figref[c]{fig:retirementenergy}). With connection dates unchanged, an extra week at N\o{}jsomheds Odde would preserve 1.18~GWh in winter or 0.56~GWh in summer.

\begin{figure}[H]
\centering
\includegraphics[trim=0bp 7bp 0bp 10bp,clip,width=\linewidth]{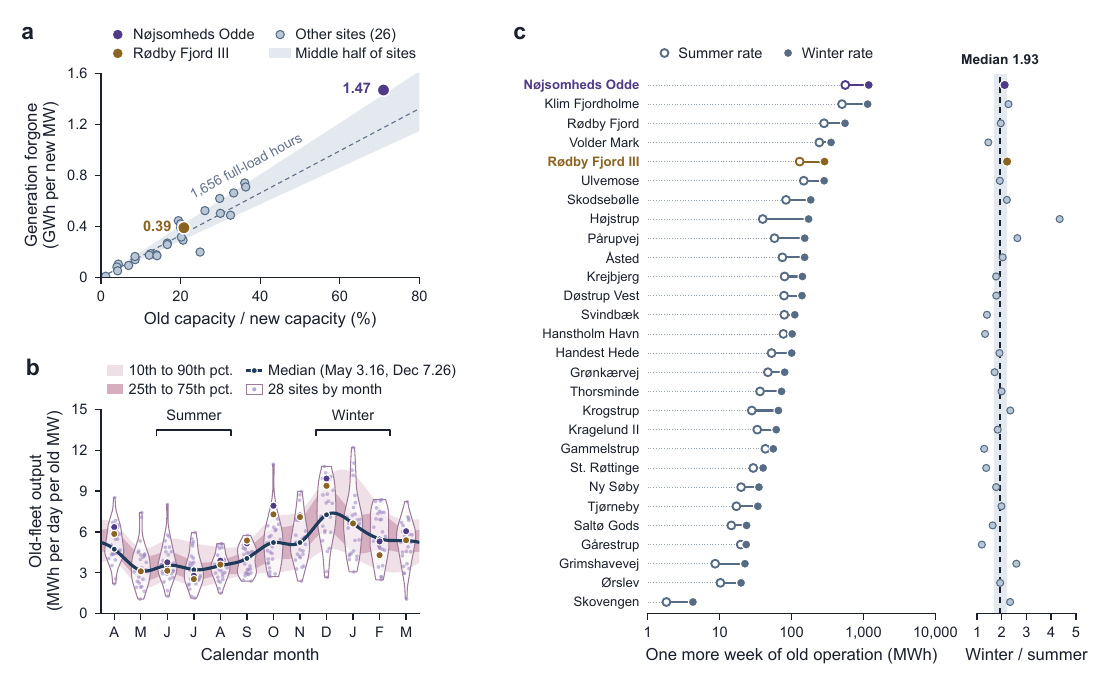}
\caption{Retirement losses. (a) First-year loss per new MW. The dashed line and shading denote the median (1,656 full-load hours) and interquartile range per retired MW. (b) Daily output per retired MW, with the 10th--90th and 25th--75th percentile ranges. (c) Summer and winter output over one extra week.}
\label{fig:retirementenergy}
\end{figure}

\subsection{Staged connection and generation performance}
\label{sec:newoutput}
\label{sec:registered}
\label{sec:bounds}

Low generation during staged connection can reflect either few days on the grid or low output on those days. To distinguish the two effects, the analysis uses each turbine's later output to estimate mature generation on its connected days. At each repowering farm \(p\), study month \(m\) is paired with the same calendar month \(b=b_p(m)\) in a reference year starting in the 13th full month after final connection or the first month after the accounting year, whichever is later. On Lolland, the reference year ran from February 2019 through January 2020.

\begin{samepage}
Turbine \(i\) at farm \(p\) generated \(Y^{\mathrm{new}}_{pbi}\) over \(D_b\) days in month \(b\). Scaling its daily mean by \(J_{pm}/J_{pb}\) adjusts for differences in local wind conditions between months \(m\) and \(b\). Weighting each adjusted rate \(q_{pmi}\) by the \(d_{pmi}\) days connected in month \(m\), including the connection date, gives mature fleet generation \(A_{pm}\) under the recorded schedule,
\begin{equation}
 q_{pmi}=\frac{Y^{\mathrm{new}}_{pbi}}{D_b}\frac{J_{pm}}{J_{pb}},
 \qquad
 A_{pm}=\sum_i d_{pmi}q_{pmi}.
 \label{eq:maturegeneration}
\end{equation}
\end{samepage}
For \(A_{pm}>0\), the delivery ratio \(Y^{\mathrm{new}}_{pm}/A_{pm}\) compares metered generation from the replacements \(Y^{\mathrm{new}}_{pm}\) with this reference.

The first replacements on Lolland connected in December, the month with the highest median daily generation per retired MW across the 28 farms. Yet metered generation (shading) remained below the mature reference (dashed outline) through February 2018, the first full month with both batches connected (\figref[a]{fig:newgeneration}). Monthly wind adjustments at the two farms tracked each other closely (\(r=0.985\), \figref[b]{fig:newgeneration}). Even with a larger downward adjustment to its February reference, R\o{}dby Fjord III delivered only 11.0\% of mature generation, compared with 62.8\% at N\o{}jsomheds Odde. In \figref[c]{fig:newgeneration}, each row tracks one turbine's delivery ratio (color) and mature generation (circle area). All 34 turbine-months below 25\% delivery (dashed boxes) occurred during these three winter months. All six turbines connected in December at R\o{}dby Fjord III were still below 25\% in February (bronze points to the right of the vertical line in \figref[d]{fig:newgeneration}). Median turbine delivery across both farms reached 98\% over March--September, after the winter peak.

\begin{figure}[H]
\centering
\includegraphics[trim=0bp 6bp 0bp 13bp,clip,width=\linewidth]{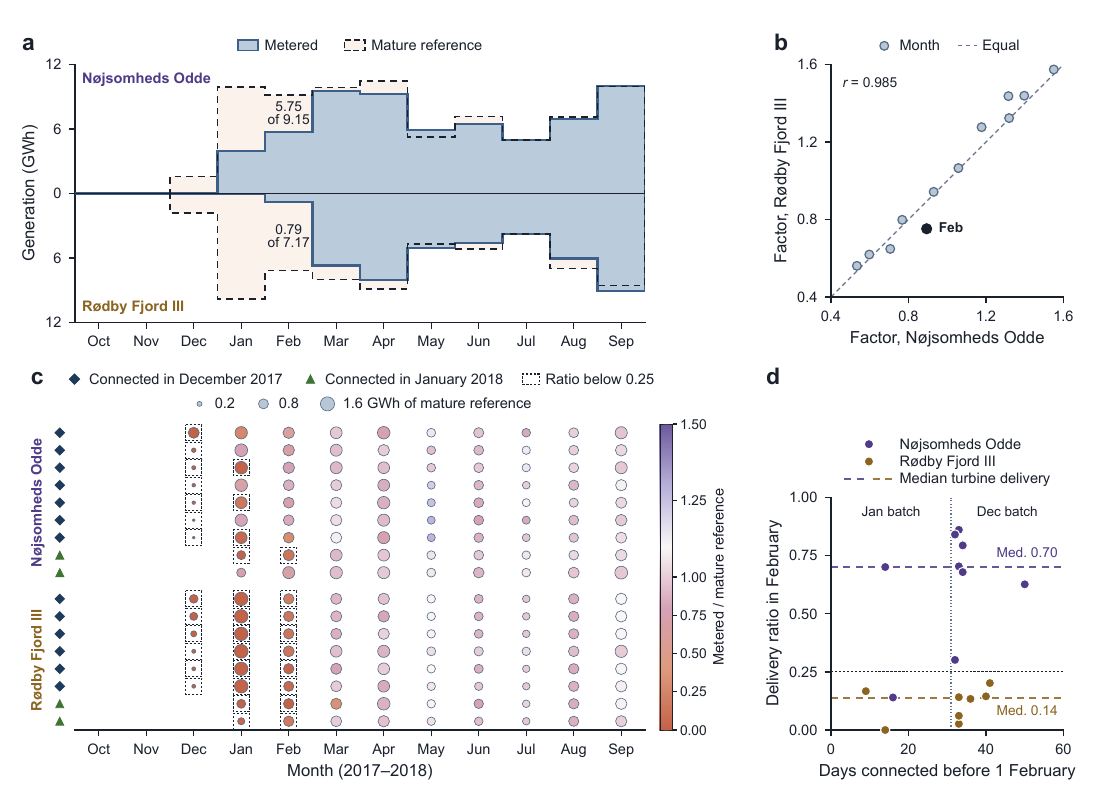}
\caption{Generation on Lolland, October 2017--September 2018. (a) Metered and mature generation. (b) Wind adjustments \(J_{pm}/J_{pb}\). (c) Turbine delivery by month for December (diamonds) and January (triangles) batches. (d) February delivery versus days connected, with dashed lines for farm medians.}
\label{fig:newgeneration}
\end{figure}

The immediate benefit of connecting turbines in stages depends on what they deliver before the last turbine connects. When a monthly reading spans that date, the turbine rating bounds this early contribution. A turbine rated at \(P\)~MW supplying \(Y\)~MWh over \(T\) registered days can generate at most \(24P(T-h)\)~MWh outside an interval of \(h\) registered days. Any excess must fall within the interval, where output cannot exceed \(Y\) or \(24Ph\). Assuming zero generation before registration, output \(E_{\mathrm{month}}\) within the interval satisfies
\begin{equation}
 \max\{0,Y-24P(T-h)\}\leq E_{\mathrm{month}}\leq\min\{Y,24Ph\}.
 \label{eq:startupbounds}
\end{equation}
Missing readings widen the bounds to \(0\leq E_{\mathrm{month}}\leq24Ph\). Here \(h\) counts the days each turbine was connected before the last turbine came online. Summing the bounds across turbines and months gives the range of energy that would have been lost by postponing all connections until that date, holding old generation and subsequent new output fixed. At the 29 farms with multiple batches, the reference for each turbine is its mean daily output in the same month one year later. To adjust for wind conditions, this mean is scaled by the median ratio of daily output in the study month to that a year later at 12 nearby turbines. In \figref[a]{fig:staged}, solid bars give minimum delivery shares, fading extensions reach the upper bounds and dots on the right indicate mature generation. More time on the grid did not guarantee higher generation. At Thorsminde near L\aa{}sby, two 3.6~MW turbines supplied at least 746.22~MWh in 47 turbine-days, over 11 times the maximum of 62.23~MWh from seven equally rated turbines in 167 turbine-days at R\o{}dby Fjord III.

\begin{figure}[!htbp]
\centering
\includegraphics[trim=0bp 6bp 0bp 0bp,clip,width=\linewidth]{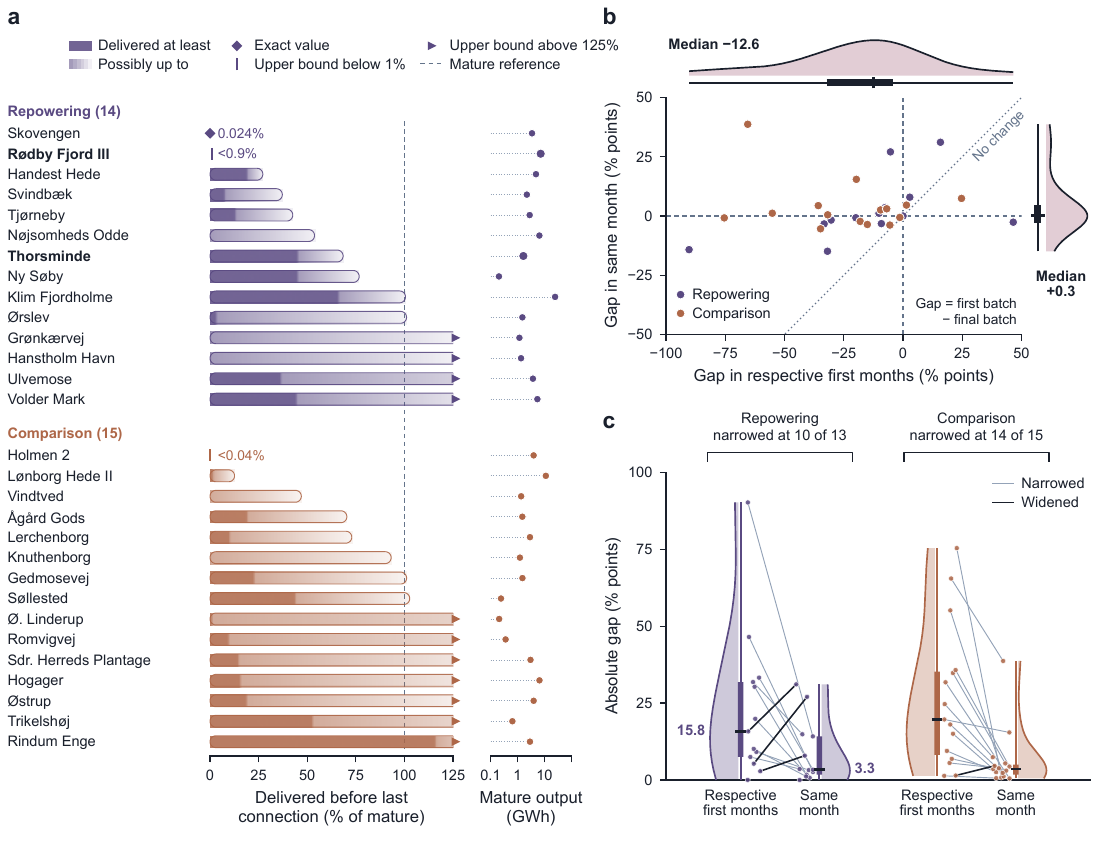}
\caption{Staged connection. (a) Delivery relative to mature output before final connection at 29 farms. Diamonds mark exact values, ticks upper bounds below 1\% and arrows those above 125\%. (b) Signed gaps between batches at 28 farms, with marginal densities and quartiles. (c) Absolute gaps by farm, with widening gaps in dark lines.}
\label{fig:staged}
\end{figure}

Earlier connection also gave the first batch more time for commissioning. To assess whether this translated into higher delivery once both batches were connected, \figref[b]{fig:staged} compares 13 repowering and 15 comparison farms. A zero reading at a fixed reference turbine excluded Klim Fjordholme. The median difference in delivery ratios (first minus last) narrowed from \(-12.6\) percentage points in each batch's first full month (horizontal axis, 95\% interval \([-31.8,-5.5]\)) to \(+0.3\) points in their first common full month (vertical axis, \([-2.3,3.6]\)). Only the first batch's evaluation month changes, so the 25 points above the diagonal indicate improvement in that batch. The absolute gap narrowed at 10 of 13 repowering farms and 14 of 15 comparison farms (descending lines in \figref[c]{fig:staged}). Yet similar delivery ratios could mask low output across the farm. In the first common full month, the two batches delivered 88.1\% and 89.8\% of mature generation at Thorsminde but only 11.8\% and 8.2\% at R\o{}dby Fjord III.

To test how much these delivery ratios depend on the local reference, an alternative estimate uses reanalysis winds to adjust metered generation~\cite{staffell2016}. At farm \(p\), hourly ERA5 wind speeds at 100~m and a normalized power curve \(g\) with rated speed \(U_r=12\)~m\,s\(^{-1}\) give monthly wind potential \(W_{pm}\) in full-load hours (\ref{app:balances}). The two-year reference \(\widehat Y^{\mathrm{wind}}_{pm}\) averages the metered output for the same month in each of the next two years, adjusted for wind conditions and month length,
\begin{equation}
 \widehat Y^{\mathrm{wind}}_{pm}
 =\frac{1}{2}\sum_{a=1}^{2}
 Y^{\mathrm{new}}_{p,m+12a}\frac{W_{pm}}{W_{p,m+12a}} ,
 \label{eq:windreference}
\end{equation}
where \(Y^{\mathrm{new}}_{p,m+12a}\) is metered generation one or two years later (\(a=1,2\)). Batch estimates use only the corresponding batch's output. In February 2018, changing from the local to the two-year reference raised the estimated delivery ratio from 62.8\% to 80.0\% at N\o{}jsomheds Odde. At R\o{}dby Fjord III, delivery remained low under either reference (11.0\% and 11.8\%).

\FloatBarrier

\subsection{Sources of generation shortfalls}
\label{sec:losses}
\label{sec:batchpersistence}

At R\o{}dby Fjord III, low output persisted after the last turbine connected. To isolate the contribution of connection timing, the analysis holds the mature daily rates \(q_{pmi}\) from \eqrefc{eq:maturegeneration} fixed across three schedules at each of the 28 repowering farms. With all replacements connected throughout month \(m\), potential generation is \(F_{pm}=D_m\sum_i q_{pmi}\). Connecting all turbines on the first connection date gives \(I_{pm}=s_{pm}\sum_i q_{pmi}\), where \(s_{pm}\) counts days in \(m\) on or after that date. The recorded dates give \(A_{pm}\). The monthly shortfall can then be decomposed as
\begin{equation}
 F_{pm}-Y^{\mathrm{new}}_{pm}
  =\underbrace{(F_{pm}-I_{pm})}_{\text{Before first connection}}
   +\underbrace{(I_{pm}-A_{pm})}_{\text{Between connections}}
   +\underbrace{(A_{pm}-Y^{\mathrm{new}}_{pm})}_{\text{After connection}} .
 \label{eq:terms}
\end{equation}
Summing the first two terms of \eqrefc{eq:terms} over the accounting year gives the waiting loss \(L_{\mathrm{wait}}=\sum_m(F_{pm}-A_{pm})\). This is the energy that earlier connection could have added had the turbines operated at mature rates on the days gained. The third term sums to \(L_{\mathrm{post}}=\sum_m(A_{pm}-Y^{\mathrm{new}}_{pm})\), the shortfall relative to mature output on the days each turbine was connected.

N\o{}jsomheds Odde connected its first replacement nine days before R\o{}dby Fjord III, yet its remaining turbines accumulated nearly twice as many turbine-days of waiting after the first connection. The branch widths in \figref[a]{fig:losscomponents} show how this longer wait largely offset the earlier start, leaving both farms with waiting losses of about 39~GWh. Of the additional 18.60~GWh generated in the first year by the replacements at N\o{}jsomheds Odde, only 0.61~GWh came from lower waiting losses. Higher full-year potential accounted for 9.95~GWh and a smaller shortfall on connected days for 8.04~GWh. At both farms, waiting dominated the December shortfall. By January, when the last turbines connected, low output on connected days accounted for the larger share (\figref[b]{fig:losscomponents}). At N\o{}jsomheds Odde, the January shortfall on connected days reached 5.93~GWh, over four times the waiting loss of 1.43~GWh. Later output above the mature reference (hatched) partly offset these losses.

\begin{figure}[!htbp]
\centering
\includegraphics[trim=0bp 10bp 0bp 4bp,clip,width=\linewidth]{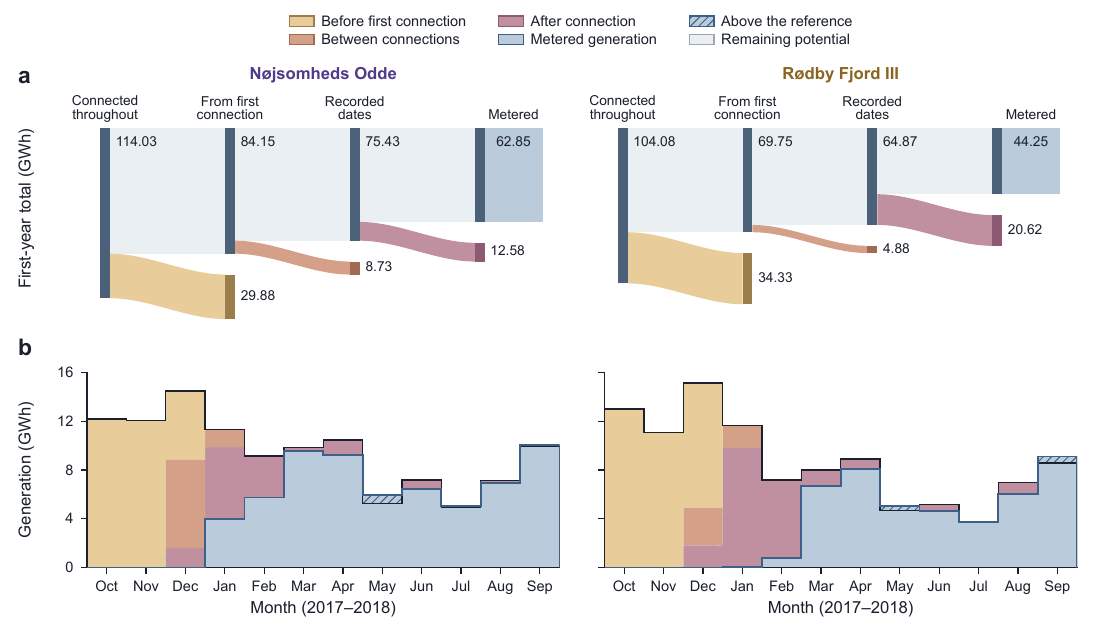}
\caption{Sources of the generation shortfall on Lolland. (a) First-year losses by stage in \eqrefc{eq:terms}. (b) Monthly potential \(F_{pm}\) (black) and metered generation (blue).}
\label{fig:losscomponents}
\end{figure}

The two Lolland farms had the largest losses between connections among the 28 sites (\tabref{tab:all_projects}). Across the sample, median losses before the first connection far exceeded those between connections, both at farms with at least one full month of closure (12.65 versus 0.36~GWh) and at the remaining farms (2.12 versus 0.11~GWh). Even at N\o{}jsomheds Odde, recovering all 8.73~GWh lost between connections would have required the later turbines to operate at mature rates on the days gained. Turbines already on the grid during that interval supplied at most 3.48~GWh against a mature reference of 6.46~GWh.

Even farms that completed connection at nearly the same time differed sharply in subsequent delivery. The three farms in \figref[a]{fig:recoverypriority} connected their last turbines within two weeks of one another in February 2018. The ratio of filled to open circle areas shows the share of mature generation delivered each month. Gr{\o}nk{\ae}rvej finished last yet delivered 84.8\% of mature generation over March--September, compared with 33.7\% at Handest Hede. Skovengen supplied just 36~kWh against a reference of 21.86~GWh. At Handest Hede, generation rose from 1.39~GWh in May to 1.74~GWh in September, but the share delivered fell from 57.5\% to 27.6\% as mature generation more than doubled. The March--September shortfall alone reached 20.77~GWh, exceeding the entire first-year waiting loss of 14.05~GWh.

\begin{figure}[!htbp]
\centering
\includegraphics[trim=0bp 3bp 0bp 0bp,clip,width=\linewidth]{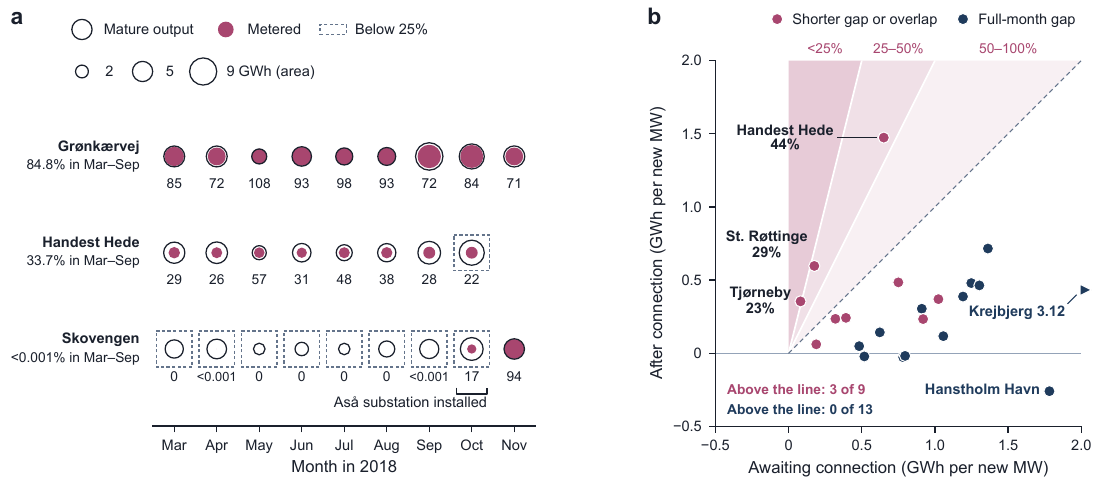}
\caption{Shortfalls before and after connection. (a) Numbers below the circles give monthly delivery as a percentage of mature output. Dashed boxes indicate delivery below 25\%. The accounting year at Handest Hede ended in October. (b) Shading above the diagonal marks the share of the post-connection shortfall equivalent to the waiting loss. The arrow marks Krejbjerg (3.12~GWh per new MW awaiting connection).}
\label{fig:recoverypriority}
\end{figure}

\hyperref[fig:recoverypriority]{Figure~\ref*{fig:recoverypriority}b} compares the two losses per new MW over the full accounting year at the 22 farms with both waiting and connected days. Four other farms had all replacements connected by day one and two had none connected by year end. Waiting losses dominated at all 13 farms with at least one full month of closure (below the diagonal). At three of the nine farms with shorter gaps or overlaps, the shortfall on connected days was larger (above the diagonal). At these farms, recovering less than half the first-year shortfall on connected days would match the entire waiting loss. The required fraction \(L_{\mathrm{wait}}/L_{\mathrm{post}}\) (shading) ranged from 23.0\% to 44.1\% across Tj{\o}rneby, St.~R{\o}ttinge and Handest Hede.

\subsection{Determinants of energy recovery}
\label{sec:balance}
\label{sec:yearone}

New turbines can begin to offset retirement losses well before reaching mature output. In February 2018, the replacements at R\o{}dby Fjord III delivered only 11.0\% of mature generation, yet their output of 0.789~GWh exceeded the old fleet's expected 0.721~GWh. The monthly surplus narrowed the cumulative deficit from 5.14 to 5.07~GWh.
\begin{samepage}
At farm \(p\), the retirement loss \(B^{\mathrm{old}}_{pm}-Y^{\mathrm{old}}_{pm}\) accounts for any old turbines still generating. Subtracting it from metered replacement generation \(Y^{\mathrm{new}}_{pm}\) and summing over \(H\) months from the first retirement month \(r_p\) gives the cumulative net gain \(N_p(H)\),
\begin{equation}
 N_p(H)=\sum_{m=r_p}^{r_p+H-1}
 \left[Y^{\mathrm{new}}_{pm}-
 \left(B^{\mathrm{old}}_{pm}-Y^{\mathrm{old}}_{pm}\right)\right].
 \label{eq:balance}
\end{equation}
\end{samepage}
All schedules retain the original \(r_p\) to cover the same wind conditions. The break-even month is the first from which \(N_p(H)\) remains nonnegative through month 24. Each row in \figref[a]{fig:paired} tracks a farm's cumulative deficit (red) or gain (blue) per new MW. Open circles mark first connection and framed cells the first net gain. R\o{}dby Fjord III recovered its cumulative capacity deficit in January 2018 but took until March to offset its peak energy deficit of 5.14~GWh. At N\o{}jsomheds Odde, the energy deficit peaked at 18.47~GWh and both balances recovered in June.

The two farms required different shares of mature generation to break even. Over the months \(\mathcal M_p(H)\) in \eqrefc{eq:balance}, mature generation under the recorded schedule totals \(A_p(H)=\sum_{m\in\mathcal M_p(H)} A_{pm}\). For \(A_p(H)>0\), the share required to break even \(\eta_{\mathrm{req}}(H)\) and the observed delivery ratio \(\eta_{\mathrm{obs}}(H)\) are
\begin{equation}
 \eta_{\mathrm{req}}(H)=
 \frac{\sum_{m\in\mathcal M_p(H)}(B^{\mathrm{old}}_{pm}-Y^{\mathrm{old}}_{pm})}{A_p(H)},
 \qquad
 \eta_{\mathrm{obs}}(H)=
 \frac{\sum_{m\in\mathcal M_p(H)}Y^{\mathrm{new}}_{pm}}{A_p(H)} .
 \label{eq:deliveryshares}
\end{equation}
Since \(N_p(H)=A_p(H)[\eta_{\mathrm{obs}}(H)-\eta_{\mathrm{req}}(H)]\), recovery can follow two paths. In \figref[b]{fig:paired}, upward movement from month six (thin end) to month twelve (dot) indicates improved delivery. Leftward movement indicates a falling requirement as mature generation on connected days grows proportionally faster than retirement losses. Either can move a farm above the diagonal into surplus.

By month six, R\o{}dby Fjord III had broken even despite generating less electricity. It delivered 28.2\% of mature generation, exceeding the 25.9\% required. At N\o{}jsomheds Odde, the larger retiring fleet raised the requirement to 99.0\%, well above the 63.2\% delivered. Connection timing also mattered at Volder Mark and Ny S\o{}by, where the ratios of retired to new capacity were similar (about 36\%). The first turbines connected in month three at Volder Mark and month five at Ny S\o{}by. The share of full six-month potential \(\sum_{m\in\mathcal M_p(6)}F_{pm}\) available on connected days was 57.1\% and 24.7\%, respectively. Volder Mark needed to deliver only 26.0\% of that available generation to break even, compared with 99.2\% at Ny S\o{}by.

At mature output, all 25 farms with connected replacements could have broken even by month six, but only 21 did. The remaining four crossed the diagonal by month twelve as delivery rose and the required share fell (\figref[b]{fig:paired}). If each of these farms had maintained its first-half delivery ratio, second-half generation would have been \(\eta_{\mathrm{obs}}(6)[A_p(12)-A_p(6)]\). The lower requirement alone would have sufficed at three of the four farms. Only Skovengen needed a higher delivery ratio. At N\o{}jsomheds Odde, however, this would have left a surplus of just 0.04~GWh. Delivery reached 97.0\% over April--September, adding 15.17~GWh relative to this benchmark. The resulting first-year gain of 15.21~GWh was still less than half the 33.01~GWh at R\o{}dby Fjord III. The additional 18.60~GWh supplied by the replacements at N\o{}jsomheds Odde offset only about half the additional 36.40~GWh lost to retirement.

Krejbjerg first connected in month eight. All 26 farms with connected replacements had positive balances by month twelve and all 28 by month 24 (\tabref{tab:all_projects}). Among farms with connected replacements in the first year, median delivery was similar at the 13 with shorter gaps or overlaps and the 13 with full-month closures (90.1\% versus 91.7\%). The first group, however, retired less capacity per new MW and had a larger share of full-year potential available on connected days (91.7\% versus 62.3\%). Its median break-even requirement was therefore much lower (6.7\% versus 21.3\%, triangles in \figref[b]{fig:paired}).

\begin{figure}[!htbp]
\centering
\includegraphics[trim=0bp 6bp 0bp 1bp,clip,width=\linewidth]{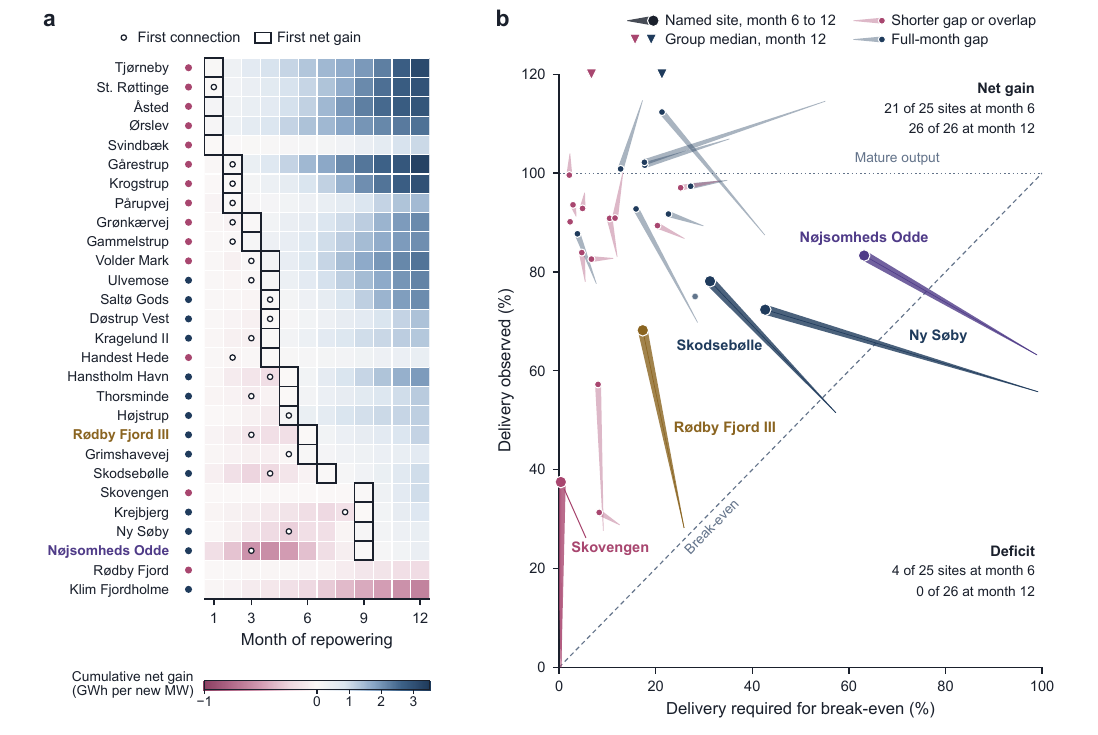}
\caption{Energy recovery. (a) Cumulative net gain per new MW at 28 farms. Dots identify gap groups. (b) Observed and required delivery at months six and twelve. Krejbjerg enters only at month twelve.}
\label{fig:paired}
\end{figure}

Across all 28 farms, a 30-day shorter interval from last retirement to first connection was associated with a 0.15~GWh increase in the first-year net gain per new MW (95\% interval 0.06--0.25, linear regression with heteroskedasticity-consistent standard errors using the HC3 correction). Adjusting for the logarithm of new capacity and the share of old turbines within four tip heights of a replacement (\tabref{tab:sample}) reduced the estimate to 0.11~GWh per MW (\(-0.01\) to 0.22) and to 0.08 (\(-0.03\) to 0.20) among the 26 farms with connected replacements. The association thus weakened after accounting for project scale and layout overlap. At an individual farm, the value of a shorter gap depends on how much electricity either fleet can deliver during the days gained.

\subsection{Accumulation and concentration of delivery shortfalls}
\label{sec:remaining}

A low break-even requirement can mask a substantial shortfall in delivery. At Skovengen, all five replacements were connected by February 1, 2018, one day before the old turbine's registered disconnection. Their first-year output of 17.33~GWh more than offset the estimated retirement loss of 0.17~GWh but reached only 37.5\% of the 46.20~GWh mature reference. For comparison across farms, the target is a common fraction \(q\) of mature generation under each farm's recorded schedule. For \(A_p(H)>0\), the cumulative gap \(D_p(H;q)\) at farm \(p\) over \(H\) months is
\begin{equation}
 D_p(H;q)=qA_p(H)-\sum_{m\in\mathcal M_p(H)}Y^{\mathrm{new}}_{pm}
          =A_p(H)[q-\eta_{\mathrm{obs}}(H)] .
 \label{eq:targetgap}
\end{equation}
A farm can therefore cover its retirement losses yet fall short of the target whenever \(\eta_{\mathrm{req}}(H)\leq\eta_{\mathrm{obs}}(H)<q\). For a given difference in ratios, the gap in GWh scales with mature generation on connected days. \tabref{tab:targetgap} sums positive year-end gaps for three targets. The median and upper quartile of first-year delivery ratios are calculated with equal weight for each of the 26 farms with connected replacements. At the median target (90.5\%), 13 farms fell short by a combined 108.36~GWh, equivalent to 18.1\% of the 598.35~GWh net gain across all 28 projects. Handest Hede, Skovengen and Svindb{\ae}k had the largest gaps at every target.

\begin{table}[H]
\centering
\caption{First-year delivery gaps at three targets. The last column gives the combined share of the three largest gaps.}
\label{tab:targetgap}
\small
\renewcommand{\arraystretch}{1.10}
\begin{tabular*}{\linewidth}{@{\extracolsep{\fill}}lrrrrr@{}}
\toprule
Benchmark & Target (\%) & Sites below & Gap (GWh) & Gap / net gain (\%) & Three sites (\%) \\
\midrule
Median & 90.5 & 13 & 108.36 & 18.1 & 68.7 \\
Upper quartile & 96.2 & 19 & 148.72 & 24.9 & 56.2 \\
Mature output & 100.0 & 22 & 178.91 & 29.9 & 50.1 \\
\bottomrule
\end{tabular*}
\end{table}
\FloatBarrier

The largest year-end gaps arose where low delivery persisted into the second half of the year. Each curve in \figref[a]{fig:targetgap} has its own zero line and rises in months below the median target. Output above target narrows the gap. At month six, the cumulative delivery ratios at R\o{}dby Fjord III and Handest Hede differed by less than one percentage point. Higher mature generation gave R\o{}dby Fjord III the larger gap in GWh. Over the next six months, however, it delivered 96.4\% of mature generation, compared with 33.0\% at Handest Hede. By year end, the gap at Handest Hede was nearly twice that at R\o{}dby Fjord III.

Both Lolland farms narrowed their gaps over the second half of the year, whereas the gaps at Skovengen and Svindb{\ae}k grew through month nine. Colored bands in \figref[b]{fig:targetgap} link each highlighted farm's share of mature generation to its share of the total gap at each target. Handest Hede, Skovengen and Svindb{\ae}k together accounted for 16.4\% of mature generation but 68.7\% of the gap to the median target. Raising the target to full mature output reduced their share to 50.1\% as gaps elsewhere grew faster.

\begin{figure}[!htbp]
\centering
\includegraphics[trim=0bp 13bp 0bp 9bp,clip,width=\linewidth]{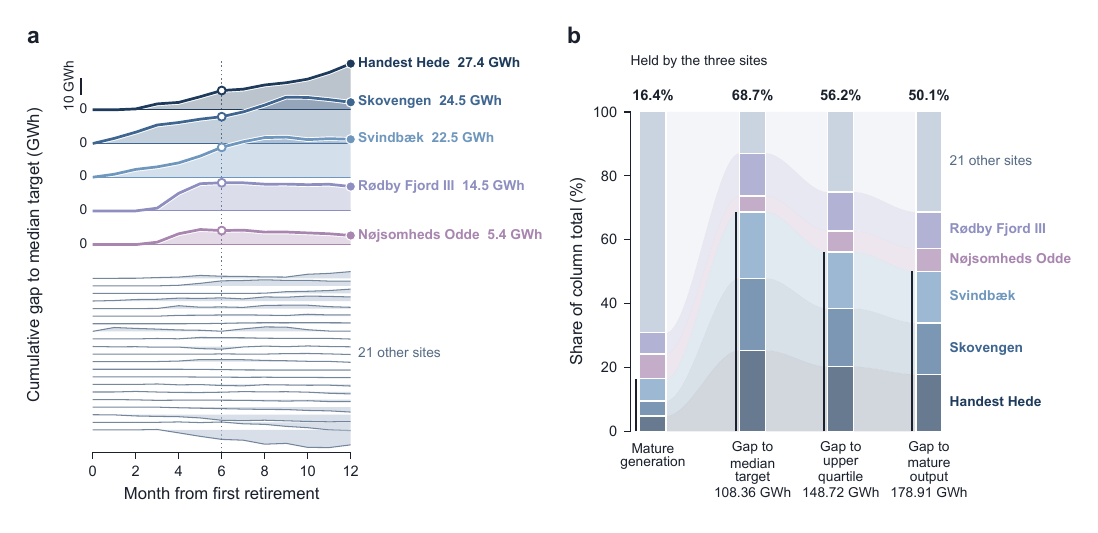}
\caption{First-year shortfalls. (a) Cumulative gaps to the median target, ranked by year-end gap. Circles mark months six (open) and twelve (filled) for the top five. (b) Shares of mature generation and shortfalls. Black bars combine the three largest contributors.}
\label{fig:targetgap}
\end{figure}

At Skovengen and Svindb{\ae}k, all replacements were already connected when the accounting year began. Earlier connection could add no generating days that year, so the scope for improvement depended on turbine readiness and grid access. At farms with a gap between fleets, the first decision was how long existing turbines could keep generating without displacing exports from their replacements.
\FloatBarrier

\section{Timing of turbine retirement}
\label{sec:handover}

During the 47-day closure at N\o{}jsomheds Odde, the old turbines could have supplied an estimated 8.63~GWh. The construction schedule determines how much of this generation could have been retained without delaying connection. Any further extension requires weighing the extra output of the old turbines against the exports displaced by later commissioning. If grid access remains uncertain, operators must also decide how much flexibility to reserve when scheduling dismantling.

\subsection{Energy trade-offs in delayed retirement}
\label{sec:fixed}
\label{sec:strategies}
\label{sec:seasonalretention}

Dismantling can take several weeks~\cite{hanstholmplan} and may have to finish by the time the replacements enter service~\cite{skodseplan}. At farm \(p\), \(L\) of the \(g_p\) whole days between last retirement and first connection are reserved for work requiring the old fleet to be offline. If construction and generation can overlap for up to \(k\) days, farms with \(g_p\geq L\) can defer retirement by \(b=\min(k,g_p-L)\) days without delaying connection. The main scenario assumes 28 days offline and up to 14 days of parallel work. Of the 19 farms that met the minimum separation and began connecting replacements within the first year, 18 could have retained an estimated 5.10~GWh in total if the old turbines had remained operable. Nearly half of this estimate (2.42~GWh) comes from N\o{}jsomheds Odde, where output fell sharply before the first registered retirement (\figref[a]{fig:legacyvalidation}). Two extra weeks there could have preserved the equivalent of 15.9\% of the farm's first-year net gain.
\label{sec:construction}

Extending each old turbine's service by \(x\) days retains an estimated \(R(x)\)~GWh. The estimate weights monthly fleet output in \eqrefc{eq:oldgeneration} by each turbine's share of rated capacity and the fraction of each month gained. Each day beyond \(b\) is assumed to delay all connections by one day, so \(d=\max(x-b,0)\). With a four-week limit on continued operation and \(T\) days between the planned final connection and the deadline, the longest extension is \(x_{\max}=\min(28,b+T)\). In the retrospective comparison, a delay displaces \(E(d)\)~GWh, the sum of each replacement's output over its first \(d\) days on the grid. If \(C\) denotes any subsequent net loss within the year (negative for a gain), the change in generation relative to the recorded schedule, in GWh, is
\begin{equation}
 \Delta N(x,d)=R(x)-E(d)-C .
 \label{eq:handover}
\end{equation}

At Skodseb\o{}lle, two extra weeks of operation would have left connection dates unchanged, while a third would have pushed the final connection to the deadline. Both schedules preserve the first two weeks of old generation. Only the third week's output can offset the loss of each replacement's first week on the grid. More generally, delaying connection improves on parallel work alone if \(R(x)-R(b)\) exceeds \(E(d)+C\). The first \(d\) days may cover only part of a calendar month, so monthly readings generally constrain \(E(d)\) to an interval. Summing the bounds in \eqrefc{eq:startupbounds} across turbines and months and converting MWh to GWh gives its limits, \(E_{\min}(d)\) and \(E_{\max}(d)\). For \(x>b\), the gain over parallel work alone satisfies
\begin{equation}
 R(x)-R(b)-E_{\max}(d)-C
 \ \leq\ \Delta N(x,d)-R(b)\ \leq\
 R(x)-R(b)-E_{\min}(d)-C .
 \label{eq:breakrange}
\end{equation}
With subsequent output held fixed (\(C=0\)), a positive lower bound favors delay and a negative upper bound favors the planned dates. Only when the interval spans zero can the unknown timing of generation within the month affect the ranking.

For planning, historical output by calendar month gives the estimate \(\bar R\) of retained generation (\(J_{pm}=1\) in \eqrefc{eq:oldgeneration}). For an extension of \(x=b+d\) days with \(d>0\), let \(\bar f_{\mathrm{old}}\) denote the old turbines' capacity-weighted mean capacity factor over the additional \(d\) days. With old and new fleet capacities \(P_{\mathrm{old}}\) and \(P_{\mathrm{new}}\) in MW, the new fleet's break-even capacity factor over each replacement's first \(d\) days is
\begin{equation}
 f^*=\frac{\bar R(x)-\bar R(b)-C}{0.024P_{\mathrm{new}}d}
    =\frac{P_{\mathrm{old}}}{P_{\mathrm{new}}}\,\bar f_{\mathrm{old}}
     -\frac{C}{0.024P_{\mathrm{new}}d}.
 \label{eq:earlyfactor}
\end{equation}
The factor \(0.024\) converts MW-days to GWh. An initial capacity factor above \(f^*\) favors the planned dates, while one below it favors delay. For \(C=0\), the threshold rises with both the ratio of old to new capacity and the seasonal capacity factor of the old turbines. Higher winter output from the old turbines raised the threshold at all 19 farms (\figref[a]{fig:thresholds}). At an assumed initial capacity factor of 5\% (dashed line), eight farms, including R\o{}dby Fjord III, would benefit from connecting on schedule in summer but delaying in winter. At N\o{}jsomheds Odde, the old fleet had 71\% of the capacity of its replacements, keeping the threshold above 5\% year-round.

\begin{figure}[H]
\centering
\includegraphics[trim=0bp 7bp 0bp 12bp,clip,width=\linewidth]{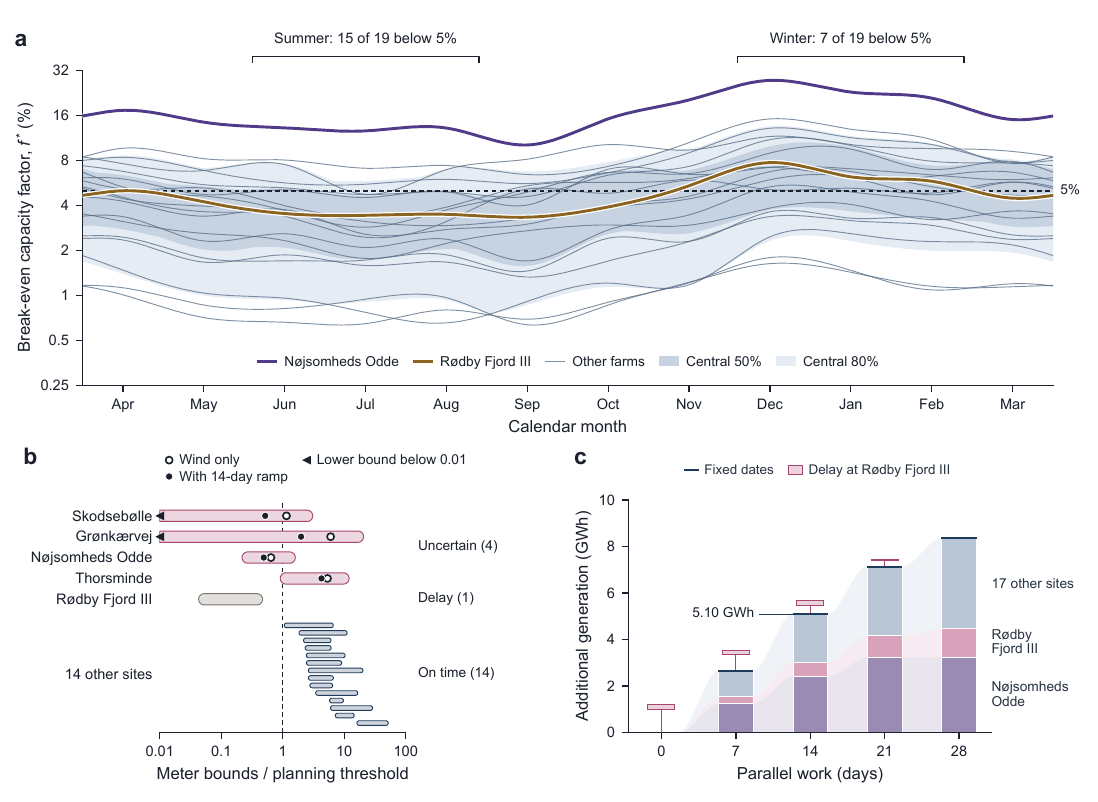}
\caption{Retirement timing at 19 farms. (a) Monthly thresholds with central 50\% and 80\% bands. (b) Initial capacity factors relative to thresholds. Arrows mark lower bounds below 0.01. (c) Gains at fixed dates (columns) and bounds with further delay at R\o{}dby Fjord III (boxes).}
\label{fig:thresholds}
\end{figure}

For the longest feasible delay, the bars in \figref[b]{fig:thresholds} give the range of initial capacity factors consistent with meter readings, divided by the planning threshold \(f^*\). The entire range exceeds unity at 14 farms, favoring the planned dates. Only at R\o{}dby Fjord III does it fall entirely below unity, favoring delay. D\o{}strup Vest had nearly the same threshold for a two-week delay, yet its replacements delivered at least twice the required output.

At three of the 14 farms, the loss from delaying connection exceeded even the old turbines' output at full power (\(E_{\min}(d)>0.024P_{\mathrm{old}}d\)). No estimate of old turbine output is needed in these cases. This test also resolves the choice at N\o{}rhede til Hjortmose, outside the main sample because one replacement lacked readings for its first three days. Two weeks of operation beyond parallel work could retain at most 3.528~GWh. Even with zero output on the missing days, the resulting delay would displace at least 5.665~GWh. With subsequent output unchanged, keeping the planned dates would therefore deliver over 2.13~GWh more.

At four farms the bars in \figref[b]{fig:thresholds} cross unity, leaving the choice open. At Skodseb\o{}lle, allocating monthly generation in proportion to daily wind potential from ERA5 puts the first week's capacity factor above the threshold (open circle). Weighting that potential by an assumed availability rising linearly from \(1/14\) on day one to unity on day 14 puts it below the threshold (filled circle). Both allocations respect monthly readings and daily rated limits. The choice thus depends on how quickly the replacements could use the wind available in their first week.

The farms with the most to gain from parallel work need not benefit from delaying connection. In \figref[c]{fig:thresholds}, the stacked columns show wind-adjusted gains at fixed connection dates. N\o{}jsomheds Odde contributed the most at 14 days, yet the benefit of a further delay remained uncertain. At R\o{}dby Fjord III, low initial output meant that the generation retained beyond \(b\) exceeded \(E_{\max}(d)\) for the longest feasible delay. The boxes bound the total gain across all 19 farms when this delay is included. Each extra day of parallel work at R\o{}dby Fjord III shortened the feasible delay by one day, reducing its additional benefit. With two weeks of parallel work, the 5.10~GWh retained at fixed dates accounted for 90--93\% of the total gain of 5.48--5.68~GWh.

\FloatBarrier

\subsection{Effects of grid constraints on retirement timing}
\label{sec:access}

At R\o{}dby Fjord III, meter readings favored a two-week delay over the planned dates but left open whether a shorter delay would deliver more electricity. The answer depends on when the grid begins to accept power and how much it can accommodate~\cite{energinet2024}.

The hourly model compares 325 feasible schedules across the 19 farms. The model takes each recorded connection date as the planned start of commissioning, which can proceed before exports begin. The grid can accept up to \(K\)~MW starting \(\tau\) days after the first planned connection. Keeping the old turbines in service for \(d\) days beyond the period of parallel work postpones each replacement's commissioning by \(d\) days while the grid access date stays fixed. For turbine \(i\) of rated capacity \(P_i\), the commissioning factor \(a_{it}(d)\) is zero before its scheduled start, rises linearly from \(1/14\) on day one to unity on day 14 and remains there. In hour \(t\) of wind year \(y\), the normalized power curve \(g\) converts the 100~m ERA5 wind speed \(u_{yt}\) to a fraction of rated power. Available power from the replacements in MW is
\begin{equation}
 Q_{yt}(d)=g(u_{yt})\sum_i P_i a_{it}(d).
 \label{eq:sitepower}
\end{equation}
\begin{samepage}
From the first hour of grid access \(t_\tau\), delivered power is the smaller of available power and the export limit. Relative to a delay of \(d\) days, the planned dates make an additional \(\Delta Q_{yt}(d)=Q_{yt}(0)-Q_{yt}(d)\geq0\)~MW available in hour \(t\). With \((x)_+=\max(x,0)\), their export advantage \(B_y\) in GWh is
\begin{equation}
 \begin{aligned}
 B_y(d,K,\tau)
 &=10^{-3}\sum_{t\geq t_\tau}
   \bigl[\min\{Q_{yt}(0),K\}-\min\{Q_{yt}(d),K\}\bigr]\\
 &=10^{-3}\sum_{t\geq t_\tau}
   \min\!\left\{\Delta Q_{yt}(d),\bigl(K-Q_{yt}(d)\bigr)_+\right\}.
 \end{aligned}
 \label{eq:exportdiff}
\end{equation}
\end{samepage}

The factor \(10^{-3}\) converts MWh to GWh. The second line of \eqrefc{eq:exportdiff} limits the benefit of earlier commissioning to the export capacity left unused by the delayed schedule. Once both schedules reach full commissioning, their outputs coincide. Averaging \(B_y\) over the same calendar dates in the three or four years preceding retirement gives \(\overline B\). Both schedules retain \(b\) days of old generation. Subtracting the old fleet's output over the additional \(d\) days gives the net energy advantage of the planned dates,
\begin{equation}
 \begin{aligned}
 V(d,K,\tau)&=\overline B(d,K,\tau)-\left[\bar R(b+d)-\bar R(b)\right]\\
            &=\overline B(d,K,\tau)-0.024P_{\mathrm{new}}d\,f^*,\qquad d>0 .
 \end{aligned}
 \label{eq:exportmargin}
\end{equation}
Here \(f^*\) is the break-even capacity factor in \eqrefc{eq:earlyfactor} with \(C=0\), since \(\overline B\) already includes the effect of commissioning on subsequent exports. The planned dates deliver more electricity when \(V>0\), and delay delivers more when \(V<0\). With \(V(0,K,\tau)=0\), the gain from delay is \(-V\). Maximizing total delivery thus amounts to minimizing \(V\) over the feasible whole-day delays \(\mathcal D=\{0,\ldots,D\}\), where \(D=x_{\max}-b\).

The same comparison applies to any two delays \(d_1<d_2\). Under the same winds and a fixed, nondecreasing commissioning profile from each turbine's start date, \(Q_{yt}(d_1)\geq Q_{yt}(d_2)\) in every hour. Raising \(K\) can only increase or preserve the export advantage of the earlier schedule. Postponing grid access removes hours in which that advantage is nonnegative. Neither change affects the old generation forgone through earlier retirement. Hence, with ties resolved in favor of the earlier date, a higher export limit never lengthens the optimal delay and later grid access never shortens it~\cite{topkis1978}.

For any given delay, \(V\) is continuous and nondecreasing in \(K\). Once earlier commissioning offsets the generation forgone, it does so at every higher limit. To justify the planned dates, the available capacity must meet the threshold for every feasible delay. The minimum such capacity is
\begin{equation}
 K_{\rm all}(\tau)=\max_{d\in\mathcal D,\ d>0}\inf\{K\in[0,P_{\rm new}]: V(d,K,\tau)\geq0\},
 \qquad \inf\emptyset=+\infty .
 \label{eq:allthreshold}
\end{equation}
An infinite threshold means that some delay delivers more electricity even at the new fleet's full rated capacity \(P_{\rm new}\).

With immediate access, a one-day delay set the highest threshold at eight of the 19 farms. For simulated waits of 2--14 days, it set the threshold at all 19. With a seven-day wait, for example, a one-day delay preserved a full day of old generation and left six days to commission the first replacements. Earlier commissioning added no exports in hours when the delayed schedule already reached the limit. Longer delays reduced the time for commissioning, so even a modest export limit could go partly unused.

Comparing only the earliest and latest dates can therefore understate the capacity needed to justify the planned schedule. For the seven-day wait, each line in \figref[a]{fig:exportthreshold} connects a farm's threshold against the longest delay (left) to its threshold against all feasible delays (right). Accounting for intermediate dates raised the median threshold from 6.89\% to 17.06\% of new capacity. At the seven farms whose lines cross the 10\% limit, the planned dates outperformed the longest delay, yet an intermediate date delivered more than either.

At R\o{}dby Fjord III, the two thresholds nearly coincide with immediate access but diverge as the wait lengthens (\figref[b]{fig:exportthreshold}). Between the curves, an intermediate date maximizes generation. Higher limits favor shorter delays (darker bands), whereas later access favors longer delays (lighter bands). The delay that sets the upper threshold need not be optimal below it. With a seven-day wait, a one-day delay set this threshold, but at a 10\% limit (2.88~MW, open circle) a three-day delay maximized generation. It left four days for commissioning before exports began and added a simulated 33~MWh over the planned schedule. A two-week delay would have left a week of export capacity unused and reduced generation by 271.5~MWh relative to the planned schedule.

\begin{figure}[H]
\centering
\includegraphics[trim=0bp 10bp 0bp 12bp,clip,width=.98\linewidth]{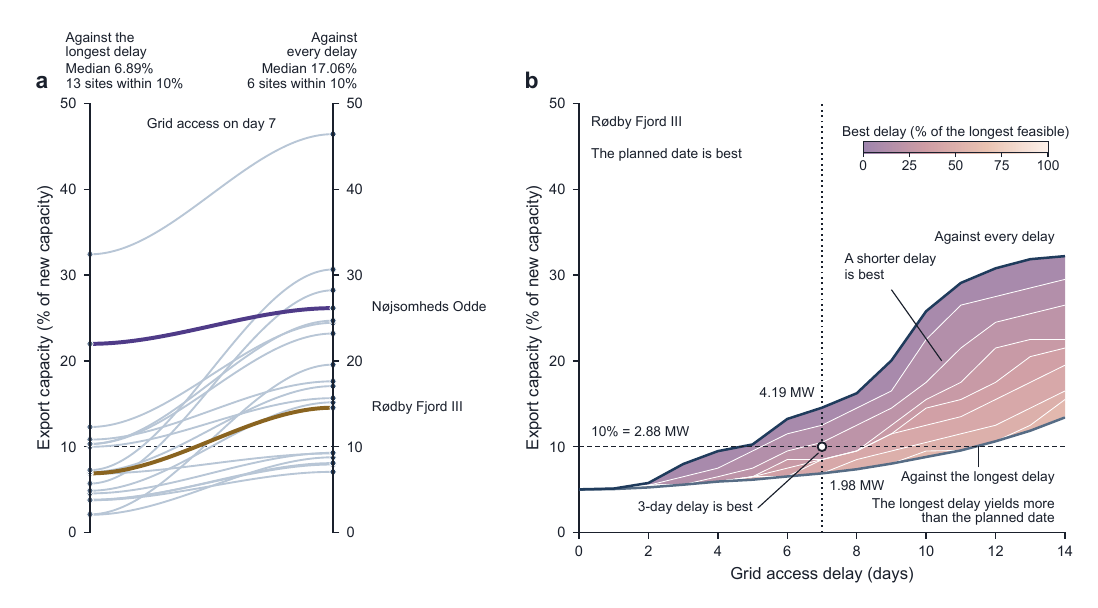}
\caption{Export capacity and retirement timing. (a) Thresholds at 19 farms after a seven-day wait. (b) At R\o{}dby Fjord III, the planned dates are optimal on or above the upper curve. Below the lower curve, the longest delay outperforms the planned dates. Shading gives the optimal delay relative to the longest feasible delay.}
\label{fig:exportthreshold}
\end{figure}
\FloatBarrier

\subsection{Retirement scheduling under uncertainty}
\label{sec:standbydate}

The three-day delay at R\o{}dby Fjord III was optimal for a particular grid access date and export limit. If access comes later than expected, a short delay can forgo generation from the old fleet. If access comes sooner, a long delay can leave too little time for commissioning. A two-stage rule lets each farm reserve one backup date alongside the planned retirement date before grid conditions are confirmed and choose between the two afterward~\cite{subramanyam2020}.

The backup extends operation by \(s\) days beyond the \(b\) days of parallel work. The set \(\Theta\) covers waits \(\tau\) of 0--14 whole days for grid access and export limits \(K\) ranging continuously from 10\% to 20\% of new capacity. For grid conditions \(\theta=(K,\tau)\), write \(V(s,\theta)=V(s,K,\tau)\) in \eqrefc{eq:exportmargin}. The rule assumes that grid conditions are confirmed before the first old turbine is due to retire under the earlier schedule. The contractor switches to the backup if \(V(s,\theta)<0\). The electricity forgone relative to the best feasible date under the same conditions is the regret. The preferred backup minimizes the largest regret across \(\Theta\)~\cite{anderson2023,jiang2013,barkom2025},
\begin{equation}
 s^*\in\underset{s\in\mathcal D,\ s>0}{\operatorname{arg\,min}}\ \max_{\theta\in\Theta}
 \left[\min\{0,V(s,\theta)\}-\min_{j\in\mathcal D}V(j,\theta)\right].
 \label{eq:standby}
\end{equation}
The first minimum gives \(V\) for the better of the two reserved dates and the second for the best delay \(j\) in the full set \(\mathcal D\). Their difference gives the regret in GWh. At a given access date, the contractor uses the backup when \(K\) is below the individual threshold for \(s\) in \eqrefc{eq:allthreshold}. On either side of the switch, the loss relative to each alternative is monotone in \(K\). Checking the endpoints of the capacity range and both sides of any switch therefore suffices.

Each farm's backup date and switching rule were chosen using historical winds and seasonal output from the old turbines, then evaluated using winds from the handover year and locally adjusted estimates of old generation. Across 19 farms, replacing the latest feasible backup with the optimized date reduced the sum of worst losses by 51.3\%, from 1.582 to 0.770~GWh. In \figref[a]{fig:standby}, each point compares the worst loss with the latest backup (horizontal axis) and the optimized backup (vertical axis). Losses fell at 15 farms below the diagonal, rose at two and were unchanged at two where the optimization selected the latest feasible date. Requiring commissioning to wait for grid access reduced the saving to 30.7\%. Part of the value of an intermediate date thus came from the time available for commissioning before exports began.

At R\o{}dby Fjord III, a seven-day backup minimized the worst loss across the full range of grid conditions considered during planning. The stepped boundary in \figref[b]{fig:standby} separates conditions favoring the planned dates (white) from those favoring the backup (shaded). With a seven-day wait for grid access, the backup would leave no time for commissioning before exports could begin. The rule therefore keeps the planned dates even at the 10\% limit where a three-day delay would be optimal if all dates were available. A longer wait leaves more time for commissioning, making the backup worthwhile at progressively higher export limits. For a ten-day wait, the rule selects the backup below about 4.10~MW (open circle).

\begin{figure}[H]
\centering
\includegraphics[trim=0bp 7bp 0bp 11bp,clip,width=\linewidth]{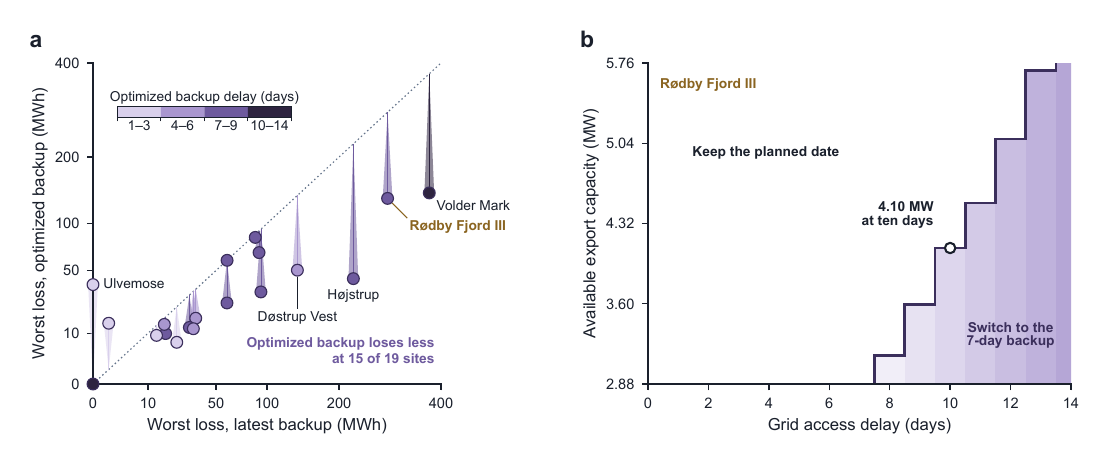}
\caption{Backup retirement dates. (a) Worst losses on square-root scales. Color indicates the optimized delay and vertical markers show distance to the line of equal losses. (b) Planned dates versus a seven-day delay at R\o{}dby Fjord III.}
\label{fig:standby}
\end{figure}

The grid conditions that produce the largest regret can differ across farms. To compare aggregate gains over parallel work alone, all 19 farms faced six common scenarios combining waits of 0, 7 or 14 days with export limits of 10\% or 20\% of new capacity. All three rules used the same historical data. One optimized backup per farm captured over 90\% of the gain from allowing all feasible dates in every scenario. In five scenarios, its gain differed from that of the latest backup by less than 0.07~GWh. With a 14-day wait and a 20\% limit, however, the optimized backup raised the gain from 1.225 to 1.852~GWh, close to the 1.857~GWh with all dates available. Here, the wait favored keeping the old turbines in service, while the higher export limit made it costly to leave too little time for commissioning.
\FloatBarrier

\section{Export constraints and capacity allocation}
\label{sec:exportallocation}

In each hour of grid access, the model gives delivered power as \(\min(Q,K)\), where \(Q\) is available power and \(K\) is the export limit. Earlier commissioning can increase delivery while the grid has capacity to spare. Once available power exceeds the limit, additional generation can reach the grid only if the limit rises. The allocation of temporary export capacity therefore depends on where, when and by how much available power exceeds the existing limit.

\subsection{Constraints on electricity delivery}
\label{sec:priority}

For the ten repowering farms that completed connection shortly before the premium expired (\secref{sec:records}), March 2018 was the first full month with all replacements connected. The March ratio expresses each farm's full-load hours (generation divided by rated capacity) as a fraction of the median at the 12 nearest eligible turbines, accounting for local wind conditions. These turbines had distinct normalized generation profiles and positive monthly readings from twelve months before first connection through March. Only Skovengen, Svindb{\ae}k and Handest Hede fell below half the local median. They recorded fewer full-load hours than the other seven farms in each of the next seven months and accounted for most of the first-year gap to the median target (\figref[b]{fig:targetgap}).

The three farms differed in what was needed to increase delivery. At Skovengen, construction of the shared substation delayed exports~\cite{ven2018}. Output rose across all three batches when Nord Energi installed the As{\aa} substation in October~\cite{nordenergi2018} and reached 93.7\% of mature generation in November. Increasing exports earlier would have required a temporary feeder or staged energization. At Svindb{\ae}k, the network operator reported a new 60~kV substation, but two companies responsible for nine turbines reported technical delays through year-end~\cite{rah2018,svmain,svwtg}. The timing of any gain therefore depended on turbine readiness. At Handest Hede, all six turbines were already exporting under a limit of 0.50~MW per turbine~\cite{handestlaug,handestewe}. Raising this limit earlier would have required spare capacity on the circuit.

At Handest Hede, monthly mean power at all six turbines remained below the limit through October (dots in \figref[a]{fig:handestlimit}). Yet as winds strengthened from May--July to August--October, generation rose by only 13--25\%, compared with 58--88\% at the 12 reference turbines. When the limit rose to 3.60~MW per turbine on November 1~\cite{handestlaug,handestewe}, mean power exceeded the former limit at all six turbines while falling at every reference turbine. Ranking each month's hours by wind speed (\figref[b]{fig:handestlimit}) reveals what the monthly means (black lines) conceal. Modeled exports (dark shading) reached the 3.00~MW farm limit in strong winds. Spare capacity in light winds could not offset the energy lost in those hours (pale shading).

The owners' records provide an independent check on the export limit inferred from March generation and wind data. At farm \(p\), the power curve \(g\) converts the 100~m ERA5 wind speed \(u_{pt}\) in hour \(t\) to a fraction of rated capacity \(P_{\rm new}\). The estimated limit \(\hat\ell_p\) in MW caps hourly power so that modeled March exports equal metered generation \(Y^{\rm new}_{p,\mathrm{March}}\) in GWh,
\begin{equation}
 10^{-3}\sum_{t\in\mathrm{March}}\min\{P_{\rm new}g(u_{pt}),\hat\ell_p\}
 = Y^{\rm new}_{p,\mathrm{March}} .
 \label{eq:marchlimit}
\end{equation}
The factor \(10^{-3}\) converts MWh to GWh. The inferred limit of 3.06~MW (2.69--3.61~MW across power curves) closely matched the documented 3.00~MW. Holding the March estimate fixed and using May--October winds gave a modeled 9.12~GWh, close to the 9.18~GWh metered. A fixed fraction of unrestricted generation also reproduced the March total but reduced output even in light winds, yielding only 7.62~GWh over May--October. The model with the documented limit preserved output in light winds and gave 8.98~GWh. Its cumulative error was closer to zero than that of the fixed fraction at every month end (\figref[c]{fig:handestlimit}). The potential gain from raising the limit thus grew as winds strengthened, even while metered generation rose.

\begin{figure}[!htbp]
\centering
\includegraphics[trim=0bp 11bp 0bp 8bp,clip,width=\linewidth]{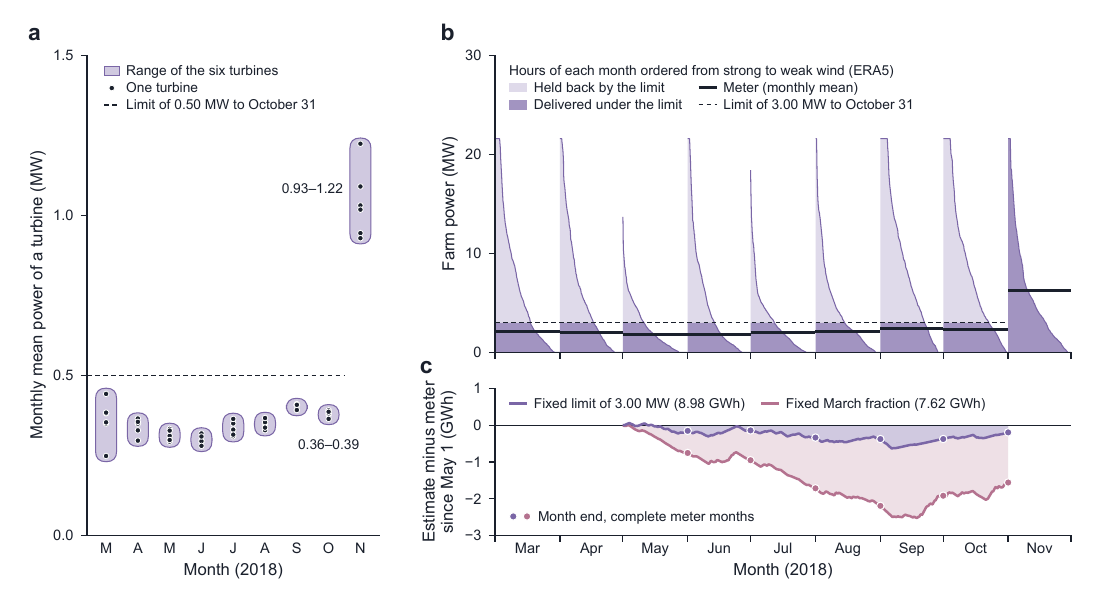}
\caption{Handest Hede in 2018. (a) Monthly mean power by turbine. (b) Modeled hourly power by wind speed rank. (c) Cumulative error with metered generation spread evenly within each month. Dots mark month ends. Values in parentheses denote modeled generation from May to October. Rated wind speed is 12~m\,s\(^{-1}\).}
\label{fig:handestlimit}
\end{figure}
\FloatBarrier

\subsection{Spatial allocation of export capacity}
\label{sec:exportgains}

To isolate the effect of site selection, two rules divide 9~MW equally among three of the ten farms. One selects the farms with the lowest March ratios and the other those with the greatest installed capacity after repowering. Both use records through March~31, leaving April for preparation. \tabref{tab:priority} compares the March rankings with metered generation, mature output and simulated gains in May--July 2018, within the first year at all ten farms. The three lowest ratios identified the three largest simulated gains under both references.

\begin{table}[!htbp]
\centering
\caption{March rankings, May--July generation and simulated gains from an extra 3~MW per farm in 2018.}
\label{tab:priority}
\small
\setlength{\tabcolsep}{2.0pt}
\begin{tabular*}{\linewidth}{@{\extracolsep{\fill}}lrrrrrrrr@{}}
\toprule
 & Rating & \multicolumn{3}{c}{March full-load hours} & \multicolumn{2}{c}{May--July (GWh)} & \multicolumn{2}{c}{Gain (GWh)} \\
\cmidrule(lr){3-5}\cmidrule(lr){6-7}\cmidrule(l){8-9}
Site & (MW) & Fleet & Nearby & Ratio (\%) & Meter & Local reference & Local & Two-year\\
\midrule
Skovengen & 17.25 & 0.0 & 178.2 & 0.0 & 0.00 & 5.45 & 3.34 & 3.43 \\
Svindb\ae{}k & 32.00 & 49.0 & 164.4 & 29.8 & 3.19 & 10.32 & 2.82 & 2.47 \\
Handest Hede & 21.60 & 74.4 & 164.1 & 45.3 & 4.17 & 9.72 & 2.37 & 1.34 \\
\addlinespace[1.5pt]
Skodseb\o{}lle & 10.80 & 140.2 & 174.8 & 80.2 & 4.53 & 5.28 & 0.80 & 0.98 \\
Ny S\o{}by & 1.80 & 224.4 & 198.9 & 112.8 & 0.94 & 1.00 & 0.09 & 0.20 \\
Gr\o{}nk\ae{}rvej & 18.00 & 252.1 & 223.3 & 112.9 & 10.75 & 10.91 & 0.38 & 0.00 \\
R\o{}dby Fjord III & 28.80 & 232.5 & 172.8 & 134.6 & 13.46 & 13.63 & 0.29 & 0.48 \\
Thorsminde & 10.80 & 242.9 & 175.1 & 138.7 & 4.88 & 4.37 & 0.00 & 0.00 \\
N\o{}jsomheds Odde & 32.40 & 295.1 & 199.2 & 148.1 & 17.38 & 17.38 & 0.28 & 0.59 \\
Hanstholm Havn & 10.80 & 376.7 & 186.0 & 202.5 & 8.98 & 6.30 & 0.00 & 0.00 \\
\bottomrule
\end{tabular*}
\end{table}

\begin{samepage}
At N\o{}jsomheds Odde, the metered and reference totals nearly coincide because surpluses in May and July offset a June shortfall. The value of additional capacity depends on how the shortfall is distributed within each month. At farm \(p\), the factor \(\gamma_{pm}\) scales the power curve so that hourly power \(q_{pt}=P_{\mathrm{new}}\min\{1,\gamma_{pm}g(u_{pt})\}\) in MW satisfies \(10^{-3}\sum_{t\in m}q_{pt}=A_{pm}\), the local reference for month \(m\) in GWh. Capping hourly power at an equivalent limit \(\ell_{pm}\) reproduces metered generation \(Y^{\mathrm{new}}_{pm}\) up to this reference. Raising each monthly limit by \(u\)~MW gives the May--July gain \(G_p(u)\) in GWh,
\begin{equation}
 \begin{aligned}
  10^{-3}\sum_{t\in m}\min(q_{pt},\ell_{pm})
   &=\min(Y^{\mathrm{new}}_{pm},A_{pm}),\\
  G_p(u)&=10^{-3}\sum_m\sum_{t\in m}\min\!\left\{u,(q_{pt}-\ell_{pm})_+\right\}.
 \end{aligned}
 \label{eq:priority}
\end{equation}
\end{samepage}
The equivalent limit gives one possible hourly distribution of the monthly shortfall. Months in which metered generation meets or exceeds the reference contribute no modeled gain. The simulation assumes turbine readiness and an available export route. For the two-year reference, \(\widehat Y^{\rm wind}_{pm}\) replaces \(A_{pm}\).
In \eqrefc{eq:exportdiff}, spare export capacity bounds the hourly gain from earlier commissioning. In \eqrefc{eq:priority}, excess power bounds the gain from added capacity. The right derivative of \(G_p\) equals \(10^{-3}\) times the number of hours with \(q_{pt}-\ell_{pm}>u\). This count cannot rise with \(u\), so \(G_p\) is concave. Despite similar shortfalls under the local reference, Skovengen could use at least part of the added capacity for nearly twice as many hours as Handest Hede.

In \figref[a]{fig:priority}, the ribbons link each farm's March ratio to its installed capacity. Since both rules selected Svindb{\ae}k, the difference in gains comes from the other four farms. For each pair, \figref[b]{fig:priority} ranks hours by power above the equivalent limit. The dark areas show how much of this excess the added capacity could accommodate. The two large Lolland farms, N\o{}jsomheds Odde and R\o{}dby Fjord III, could use it only briefly. As a result, the third megawatt at Skovengen or Handest Hede yielded more than the first at either Lolland farm.

With 3~MW per farm, the March selection yielded a simulated 8.53~GWh, 2.52 times the 3.39~GWh at the largest fleets (\figref[c]{fig:priority}). The two-year reference gave 7.23 versus 3.55~GWh. Among the 120 groups of three receiving equal shares, the March selection ranked first at each marked increment under both references and all three power curves. To assess the value of refining the shares, a separate optimization used May--July winds and meter readings. Within each group, concavity makes it optimal to assign successive increments to the farm with the highest marginal gain. The best allocation across all 120 groups yielded 8.56~GWh. Equal shares at the sites selected in March captured 99.7\% of this optimum. Site selection thus mattered far more than refining the shares.

\begin{figure}[!htbp]
\centering
\includegraphics[trim=0bp 0bp 0bp 9bp,clip,width=\linewidth]{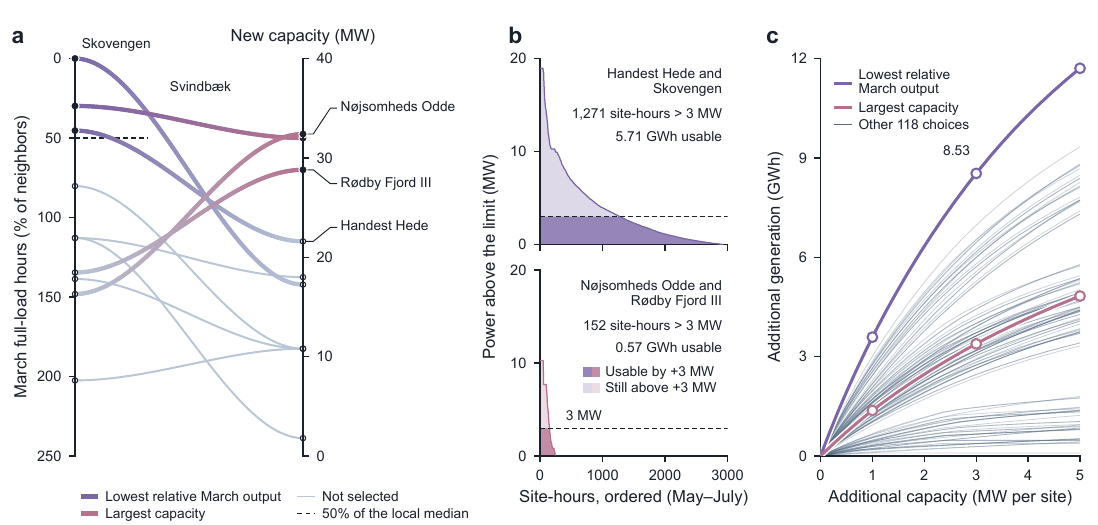}
\caption{Site selection in May--July 2018. (a) Selected farms (filled circles). (b) Simulated gains at 3~MW per farm (dark) and remaining shortfalls (pale). (c) Equal allocations across 120 groups of three farms, with circles at 1, 3 and 5~MW per farm. Simulations use the local reference and a rated wind speed of 12~m\,s\(^{-1}\).}
\label{fig:priority}
\end{figure}

If Skovengen lacked an export route, assigning its share to Skodseb\o{}lle, next in the March ranking, still yielded 5.99~GWh under the local reference. Even with a route, only a fraction \(\rho\) of the monthly shortfall \(D=10^3(A_{pm}-Y^{\rm new}_{pm})_+\) in MWh may be recoverable. The bounds below allow recoverable power \(z_t\) in hour \(t\) to vary subject to \(0\le z_t\le q_t=q_{pt}\) and \(\sum_t z_t=\rho D\) over one-hour intervals. Concentrating recovery in the hours with the highest available power minimizes the gain, \(\sum_t\min(u,z_t)\). Spreading it up to \(\min(u,q_t)\) wherever possible maximizes it. Ordering the hourly ceilings as \(q_{(1)}\geq q_{(2)}\geq\cdots\) gives the monthly bounds in MWh,
\begin{equation}
 \begin{aligned}
 G_{\min}(\rho,u)&=\sum_i\min\!\left\{u,q_{(i)},\left[\rho D-\sum_{j<i}q_{(j)}\right]_+\right\},\\
 G_{\max}(\rho,u)&=\min\!\left\{\rho D,\sum_t\min(u,q_t)\right\}.
 \end{aligned}
 \label{eq:recoverable}
\end{equation}

At 3~MW per farm and full recovery, the March selection outperformed the largest fleets for every feasible hourly profile. The break-even share \(\rho\) equates the minimum combined gain at Skovengen and Handest Hede to the maximum at the two Lolland farms with full recovery. For the reference power curve, this share was 43.5\% under the local reference and 81.0\% under the two-year reference. If the recoverable share at both Skovengen and Handest Hede exceeds the higher threshold each month, the March selection leads under either reference regardless of timing. The March ratios thus indicate where to check turbine readiness and grid access first. The timing of additional access then determines how much of this potential can be used.

\FloatBarrier

\subsection{Seasonal allocation under uncertainty}
\label{sec:joint}
\label{sec:profilecomparison}
At Handest Hede, modeled power exceeded the documented limit more often in August--October than in May--July. Deferring part of the additional capacity until autumn can reduce idle time during commissioning, but it can also curtail early delivery at farms already exporting at their limit. To isolate the effect of timing, each selected farm receives 552~MW-days, equivalent to extending the 3~MW increment in \secref{sec:exportgains} throughout May--October. Peak capacity and cost can still vary. Both 92-day periods fall within the first year at all three farms. Allocating \(v_p\)~MW to farm \(p\) in May--July therefore leaves \(6-v_p\)~MW for August--October. Under staged access, capacity cannot decrease after July, so \(0\leq v_p\leq3\).

Each March planning scenario \(\omega\) combines May--October winds from one year in 2014--2017 with a rated wind speed of 10, 12 or 14~m\,s\(^{-1}\) across all three farms. For each power curve \(g_\omega\), the limit \(\hat\ell_{p\omega}\) inferred from March generation remains fixed. At wind speed \(u_{pt\omega}\), the excess power \(h_{pt\omega}\) in MW bounds recoverable power \(z_{pt}\). An additional \(v\)~MW can therefore deliver at most \(F_{ps\omega}(v)\)~GWh over the hours \(\mathcal T_s\) of season \(s\),
\begin{equation}
 0\le z_{pt}\le h_{pt\omega}=[P_{\mathrm{new},p}g_\omega(u_{pt\omega})-\hat\ell_{p\omega}]_+,
 \qquad F_{ps\omega}(v)=10^{-3}\sum_{t\in\mathcal T_s}\min(v,h_{pt\omega}),
 \label{eq:envelope}
\end{equation}
where \(P_{\mathrm{new},p}\) is the new fleet's rated capacity and \(s=1,2\) denote May--July and August--October. Starting from 3~MW in each period, shifting 1~MW per farm to autumn increases delivery if the fourth megawatt in autumn yields more than the third in May--July. Further shifts reduce the marginal autumn gain and increase the early loss. At a rated wind speed of 12~m\,s\(^{-1}\) and full recovery, the first shift increased delivery in two wind years and reduced it in the other two. The outcome depended chiefly on the early loss, which varied by 1.92~GWh across wind years for the three farms combined. The autumn gain varied by only 0.09~GWh.

The historical mean rule chooses \(v_p\) to maximize the four-year average of \(F_{p1\omega}(v_p)+F_{p2\omega}(6-v_p)\) at 12~m\,s\(^{-1}\). This accounts for wind variability, yet commissioning delays can leave capacity idle even in strong winds. As with backup dates, the minimax rule minimizes the largest regret, here measured against the best feasible split on the same hourly profile of recoverable power. For a common split \(v_p=v\), an alternative with more early capacity has its greatest advantage when recoverable power reaches its ceiling in May--July and falls to zero in autumn. The reverse holds for an alternative with more autumn capacity. Both extremes are feasible under \eqrefc{eq:envelope}. The best common split in the first case assigns the maximum permitted 3~MW per farm to May--July. In the second it reserves all 6~MW for August--October. With \(F_{s\omega}(v)=\sum_p F_{ps\omega}(v)\), maximum regret against other common splits is
\begin{equation}
 \mathcal R(v)=\max\left\{
 \max_\omega[F_{1\omega}(3)-F_{1\omega}(v)],\quad
 \max_\omega[F_{2\omega}(6)-F_{2\omega}(6-v)]\right\}.
 \label{eq:regret}
\end{equation}
Increasing \(v\) reduces the worst early loss but raises the worst autumn loss. In \figref[a]{fig:exportstages}, the larger loss (thick line) reaches its minimum where the curves intersect. Comparing adjacent choices on the 0.25~MW grid gives 1.75~MW per farm in May--July and 4.25~MW in August--October. This preference for autumn depends on staged access. If capacity could fall after July, assigning all 6~MW to May--July would be feasible. The larger potential loss of early generation would then shift the common minimax split to 3~MW in each period.

A farm already exporting at its limit may need capacity sooner than one still commissioning turbines. The worst early and late losses at each farm are \(E_{p\omega}(v_p)=F_{p1\omega}(3)-F_{p1\omega}(v_p)\) and \(L_{p\omega}(v_p)=F_{p2\omega}(6)-F_{p2\omega}(6-v_p)\). The site-specific minimax rule selects the allocation that minimizes the worst combined loss,
\begin{equation}
 \min_{(v_1,v_2,v_3)\in\{0,0.25,\ldots,3\}^{3}}
 \max_{\omega}\sum_{p=1}^{3}\max\{E_{p\omega}(v_p),L_{p\omega}(v_p)\}.
 \label{eq:spatialregret}
\end{equation}
The worst losses can occur in different seasons at different farms. Summing each farm's larger loss before maximizing over \(\omega\) keeps the wind year and power curve common to all three. The best of the \(13^3=2{,}197\) allocations differed from the common split only at Skovengen, which reserved a further 0.25~MW for autumn. The resulting site-specific split reduced maximum regret across the planning scenarios from 9.24~GWh under the historical mean rule to 6.56~GWh.

The May--October 2018 readings constrain the monthly shortfalls used to evaluate the March decisions. The main simulation assumes full recovery and uses the local reference and the reference power curve. Under the monthly equivalent limits in \eqrefc{eq:priority}, the site-specific minimax schedule yielded 3.08~GWh less than constant access in May--July but 4.51~GWh more in August--October. The autumn gain outweighed the early loss at every farm. An alternative profile distributes the monthly shortfall \(D\) in \eqrefc{eq:recoverable} in proportion to mature power, \(z_t=Dq_{pt}/\sum_{j\in m}q_{pj}\). The site-specific rule outperformed the historical mean rule in all 24 simulations combining two profiles, two references, three power curves and full or half recovery.

The monthly readings still allow many hourly profiles of recoverable power. Comparing two allocations on the same profile eliminates hours in which they deliver equal amounts. For increments \(a>b\), only recoverable power above \(b\) can distinguish the two, and the hourly difference cannot exceed \(a-b\)~MW. At farm \(p\), modeled available power \(q_{pt}\) limits hourly recovery, while \(D_-\) and \(D_+\) bound recoverable monthly energy in MWh,
\begin{equation}
 0\le z_t\le q_{pt},\qquad D_-\le\sum_{t\in m}z_t\le D_+,\qquad
 0\le D_-\le D_+\le D .
 \label{eq:meterbox}
\end{equation}
Full recovery sets \(D_-=D_+=D\). For the common minimax split, subtracting its minimum gain from the maximum gain among the 13 common splits gives an upper bound of 12.13~GWh on regret. These extremes can require different hourly profiles. Bounding the difference directly over all shared profiles gives a sharp upper bound of 2.09~GWh for the same decision (\ref{app:tight}).

\tabref{tab:seasonallocation} compares five schedules against all 2,197 site-specific alternatives. Against this wider set, maximum regret for the common split was 2.47~GWh. The site-specific minimax rule reduced maximum regret by 34.8\% relative to the historical mean rule, from 3.70 to 2.42~GWh. A common split achieved about 96\% of this reduction. Under monthly equivalent limits, the common split increased the simulated six-month energy gain by 6.5\% (1.39~GWh) relative to constant access, and the adjustment at Skovengen added only 45~MWh.

\begin{table}[!htbp]
\centering
\caption{March decisions evaluated over May--October 2018. Site entries give May--July increments in MW. August--October increments equal 6~MW minus each entry. Gains and maximum regret are in GWh.}
\label{tab:seasonallocation}
\small
\begin{tabular*}{\linewidth}{@{\extracolsep{\fill}}lrrrrr@{}}
\toprule
Schedule & Handest Hede & Skovengen & Svindb{\ae}k & Gain & Maximum regret\\
\midrule
Constant & 3.00 & 3.00 & 3.00 & 21.36 & 5.40\\
August start & 0 & 0 & 0 & 22.09 & 6.19\\
Historical mean & 2.25 & 2.25 & 2.50 & 22.29 & 3.70\\
Common minimax & 1.75 & 1.75 & 1.75 & 22.75 & 2.47\\
Site-specific minimax & 1.75 & 1.50 & 1.75 & 22.80 & 2.42\\
\bottomrule
\end{tabular*}
\end{table}

The shaded bands in \figref[b]{fig:exportstages} show how the timing of a fully recoverable shortfall affects gains over constant access at each farm. Circles mark simulations with monthly equivalent limits. At the site-specific minimax split, only Skovengen gained under every feasible profile. At the other two farms, changing the timing alone can reverse the comparison. The combined gain from parallel work and additional exports also depends on the recoverable share of the shortfall (\figref[c]{fig:exportstages}).

\begin{figure}[!htbp]
\centering
\includegraphics[trim=0bp 7bp 0bp 11bp,clip,width=\linewidth]{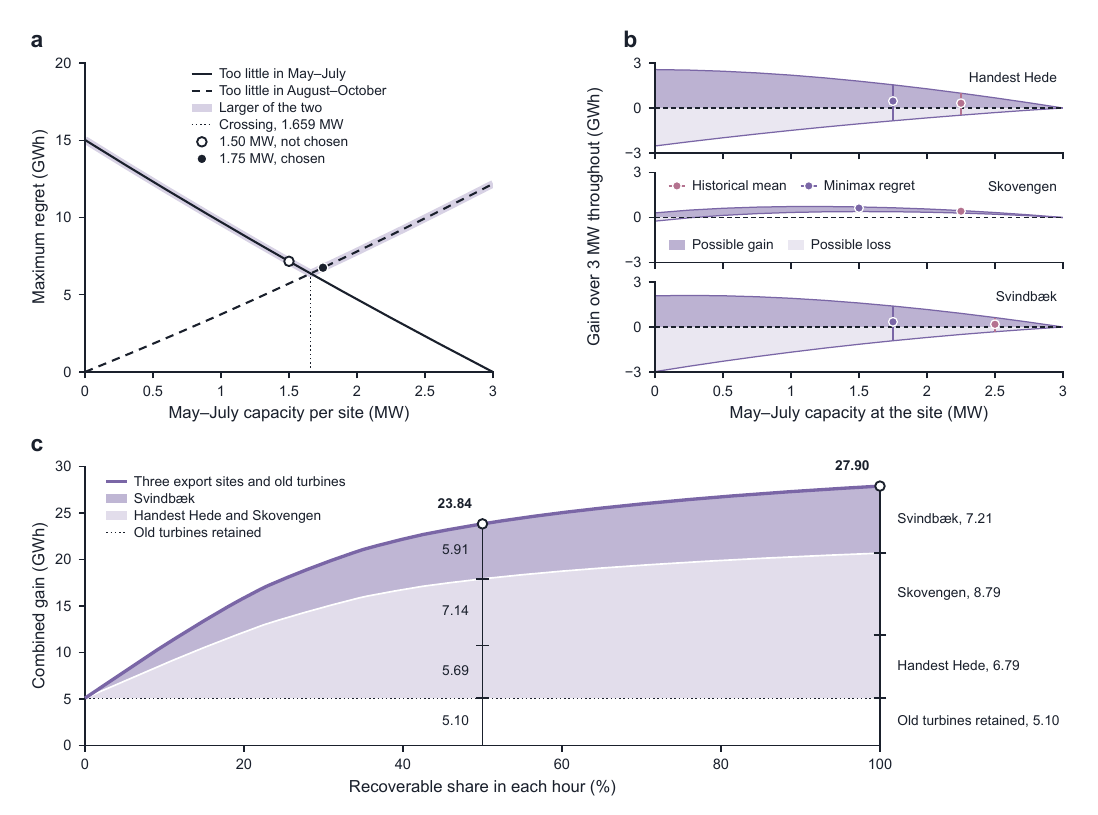}
\caption{Seasonal allocation of export capacity. (a) Worst seasonal losses for a common split and their intersection (dotted line). (b) Gains over constant access (3~MW per farm) in 2018. Vertical lines mark the historical mean and site-specific minimax allocations. (c) Combined gains under monthly equivalent limits. Vertical lines separate contributions at half and full recovery. Other allocations remain fixed when Svindb{\ae}k is omitted.}
\label{fig:exportstages}
\end{figure}
\subsection{Combined first-year energy gains}
\label{sec:combinedgain}

Continued operation of existing turbines and additional export capacity increased simulated delivery at different stages and largely at different farms. At Skovengen and Svindb{\ae}k, the fleets overlapped (\figref[c]{fig:sites}), precluding the 28-day separation assumed in \secref{sec:seasonalretention}. With turbines ready, all routes available and shortfalls fully recoverable, these two farms accounted for 70\% of the additional exports under the site-specific minimax schedule. Of the three selected farms, only Handest Hede could benefit from both measures. Its estimated 0.14~GWh of retained generation preceded connection and left the March ranking unchanged.

\tabref{tab:joint} combines the estimated 5.10~GWh retained through parallel work at 18 farms with additional exports over May--October. The seasonal schedule replaces the May--July allocation. Holding connection dates fixed excludes gains from backup schedules that delay connection. At Handest Hede, the six turbines share the seasonal increment equally above the documented limit of 0.50~MW per turbine. With additional capacity at Handest Hede alone, the combined gain reached 11.74~GWh. Adding a temporary export route at Skovengen raised it to 20.54~GWh.

\begin{table}[!htbp]
\centering
\caption{Simulated first-year gains over recorded schedules (GWh) with 552~MW-days per participating farm. The two-site cases cover Handest Hede and Skovengen. Totals use unrounded values.}
\label{tab:joint}
\small
\setlength{\tabcolsep}{3pt}
\begin{tabular*}{\linewidth}{@{\extracolsep{\fill}}lrr@{}}
\toprule
Seasonal allocation & Extra exports & Combined gain\\
\midrule
Handest Hede alone, 0.50~MW per turbine & 6.64 & 11.74\\
Two sites, Handest Hede at 0.50~MW per turbine & 15.43 & 20.54\\
Two sites, no reassignment of capacity & 15.59 & 20.69\\
Site-specific minimax, local reference & 22.80 & 27.90\\
Autumn increment limited to 4~MW per site & 22.07 & 27.18\\
Historical mean allocation & 22.29 & 27.39\\
Half of each hourly shortfall available & 18.74 & 23.84\\
Two-year wind-adjusted reference & 20.80 & 25.90\\
Rated wind speed of 10 / 14~m\,s\(^{-1}\) & 24.30 / 22.25 & 29.40 / 27.35\\
\bottomrule
\end{tabular*}
\end{table}

The bands in \figref[c]{fig:exportstages} show how much the seasonal allocation adds to retained generation (dotted line) as the recoverable share of each hour's shortfall increases. The lower band covers the same two farms. Replacing the documented limit at Handest Hede with monthly equivalent limits gives a combined 20.69~GWh at full recovery. The difference between the bands isolates the contribution of Svindb{\ae}k with the other allocations fixed. The curve flattens because a larger recoverable share adds no exports in hours when a farm already uses its full allocation. At half recovery, the three farms retained over four-fifths of the simulated export gain. With all routes available, turbines ready and shortfalls fully recoverable, the combined gain reached 27.90~GWh. This represents 4.66\% of the estimated first-year net gain of 598.35~GWh across 28 projects and 3.42\% of the 815.69~GWh metered across both fleets.

Under the same conditions, a constant increment of 3~MW per farm throughout May--October yielded a combined 26.47~GWh. Shifting capacity to August--October added 1.43~GWh without changing retirement dates or total MW-days per farm. The autumn increment rose from 9 to 13~MW across the three farms, with 4.50~MW at Skovengen and 4.25~MW at each of the other two.
Accommodating this peak requires sufficient thermal margin and compliance with voltage and protection limits on each circuit. Capping autumn increments at 4~MW per farm restricts the feasible range to \(2\leq v_p\leq3\) and lowers the late-season benchmark in \eqrefc{eq:regret} to 4~MW. The resulting minimax allocation of 2.50~MW early and 3.50~MW late per farm reduced the autumn peak to 10.5~MW. Higher early delivery preserved about 97\% of the additional exports, bringing the combined gain to 27.18~GWh. At full recovery, the contribution of Svindb{\ae}k alone was about ten times the gain from relaxing the autumn cap and reoptimizing. For these farms, securing an export route when turbines were ready mattered more than accommodating the full autumn peak.
\FloatBarrier

\section{Conclusions}
\label{sec:conclusions}

Increasing first-year electricity delivery during onshore wind repowering is challenging because future grid access remains uncertain and monthly records alone cannot establish what alternative operating decisions would have delivered. To address these challenges, this study developed a mathematical framework linking energy accounting to decisions on turbine retirement and export capacity allocation. The framework distinguishes losses incurred before connection from shortfalls arising afterward, optimizes turbine retirement and temporary export capacity allocation under uncertainty, and establishes sharp bounds on delivery differences between competing allocations without hourly generation measurements. Application to 28 Danish repowering projects combined monthly generation records and hourly wind data with counterfactual simulations, while 56 comparison wind farms provided a benchmark for early generation performance.

Assessing repowering performance requires two benchmarks that cannot be observed directly. The wind-adjusted energy balance estimated what the retired turbines would have supplied in continued operation and what their replacements could have delivered at maturity under the same wind conditions. Comparing these benchmarks with metered output revealed that retirement losses can be recovered without an increase in the delivery ratio, defined as the share of mature output actually delivered. This is possible because the share required to break even declines when cumulative mature output on connected days grows proportionally faster than retirement losses. By month twelve, all 26 projects with connected replacements had offset their retirement losses, yet three wind farms accounted for 68.7\% of the total gap to the median delivery ratio. Improving first-year electricity delivery therefore calls for both limiting retirement losses before connection and addressing concentrated shortfalls afterward.

Scheduling turbine retirement is particularly challenging when the grid access date and export limit have yet to be confirmed. By weighing the generation preserved through continued operation against the exports forgone through delayed commissioning, the hourly commissioning model established the minimum export capacity at which the planned schedule matches or outperforms every feasible delay. Under this model, a higher export limit never postpones the earliest optimal retirement date, whereas later grid access never brings it forward. When commissioning can proceed before grid access, an intermediate delay can preserve generation from the existing fleet while allowing sufficient time for the replacements to reach the export limit. Comparing only the earliest and latest feasible dates can therefore underestimate the capacity required to justify the planned schedule. Under uncertain grid conditions, reserving a single backup retirement date per farm using minimax regret captured over 90\% of the gain from full scheduling flexibility beyond parallel work alone across 19 wind farms in each of the six simulated scenarios.

\begin{samepage}
Once connection dates are established, identifying where additional export capacity would yield the greatest energy gain remains challenging because low generation alone cannot distinguish export restrictions from weak winds or incomplete commissioning. The model showed that the marginal value of additional export capacity depends on how long available power exceeds the export limit. As this limit rises, the duration of exceedance cannot increase, making the energy gain concave in added capacity. Normalizing early generation against nearby turbines helped account for local wind conditions and identify priority sites, while project records helped distinguish export restrictions from commissioning delays and unavailable export routes. Under the local wind reference, allocating 9~MW equally among the three identified farms yielded 2.52 times the simulated May--July gain from prioritizing the three largest farms and captured 99.7\% of the maximum gain achievable by optimizing both site selection and capacity shares. Identifying priority sites therefore mattered considerably more than refining individual allocations.\par
\end{samepage}

Once priority sites have been identified, uncertainty in future generation complicates the allocation of export capacity over time. Under staged grid access, minimax regret optimization balanced the risk of unused capacity during commissioning against early curtailment from delayed capacity provision, favoring a larger autumn allocation. In the reference simulation, the resulting common seasonal allocation increased the six-month energy gain by 6.5\% (1.39~GWh) over a constant allocation with the same average capacity. However, different hourly power profiles consistent with identical monthly records can reverse the ranking of competing allocations. Comparing allocations on the same hourly profile of recoverable power cancels the contributions of hours in which both deliver equal output. Bounding the remaining difference over all feasible profiles yields sharp bounds without hourly generation measurements. With fully recoverable shortfalls, this approach tightened the upper bound on regret from 12.13 to 2.09~GWh for the selected allocation among 13 common seasonal alternatives. Against the wider set of 2,197 site-specific alternatives, the minimax allocation reduced maximum regret across feasible hourly profiles by 34.8\% relative to the historical mean rule. A common seasonal allocation achieved approximately 96\% of this reduction, demonstrating that most of the benefits of site-specific optimization could be retained through a single allocation rule.

The value of earlier commissioning depends on how much additional electricity the grid can accept, while the value of expanding grid access depends on how much additional electricity the turbines can supply. Aligning these complementary processes through coordinated turbine retirement and export capacity allocation increased first-year electricity delivery by 3.42\% (27.90~GWh) over metered output in the reference simulation. More broadly, the results demonstrate that identifying the physical constraints governing electricity delivery can substantially reduce the operational flexibility and complexity needed to capture most of the benefits of detailed optimization. The proposed mathematical framework provides a quantitative basis for wind farm developers and grid operators to align fleet transition with grid access under uncertainty and limited data availability.

\section*{Data availability}
The turbine inventory accompanying Kitzing et al.~\cite{kitzing2020} (data file~1) gives project membership. The Danish Energy Agency distributes the monthly electricity and turbine registry data~\cite{ensdata,ensmonthly}. The ERA5 reanalysis was accessed through Open-Meteo~\cite{hersbach2020,openmeteo}. The terrain model and water masks are available from EcoDes-DK15~\cite{ecodesdata,ecodes}, mean wind speeds at 100~m from the Global Wind Atlas~\cite{gwadata,davis2023} and national boundaries from Natural Earth~\cite{naturalearth}. The replication files include the reference curves, reference turbine outputs, project balances, candidate schedules, the turbine-level bounds for N\o{}rhede til Hjortmose, site selections, capacity allocations and figure inputs. The processed data and analysis code are available from the first author, Fawei He (\href{mailto:hfawei@uwaterloo.ca}{hfawei@uwaterloo.ca}), upon request.

\section*{CRediT authorship contribution statement}
\textbf{Fawei He}: Conceptualization, Methodology, Software, Validation, Formal analysis, Investigation, Resources, Data curation, Writing -- original draft, Writing -- review \& editing, Visualization. \textbf{Zikang Yao}: Conceptualization, Methodology, Software, Validation, Formal analysis, Investigation, Data curation, Visualization.

\section*{Declaration of competing interest}
The authors declare that they have no known competing financial interests or personal relationships that could have appeared to influence the work reported in this paper.

\section*{Funding}
This research did not receive any specific grant from funding agencies in the public, commercial, or not-for-profit sectors.

\section*{Acknowledgments}
The authors thank the Danish Energy Agency for making the turbine records publicly available. They also thank Kitzing and co-authors for publishing the project inventory and the Copernicus Climate Change Service and Open-Meteo for providing access to ERA5 data.

\section*{Declaration of generative AI and AI-assisted technologies in the manuscript preparation process}
The authors used AI to polish the language of the manuscript and assist with figure preparation. The authors reviewed and edited the content as needed and take full responsibility for the content of the published article.

\FloatBarrier

\appendix
\counterwithin{figure}{section}
\counterwithin{table}{section}
\renewcommand{\thefigure}{\Alph{section}\arabic{figure}}
\renewcommand{\thetable}{\Alph{section}\arabic{table}}
\renewcommand{\theHfigure}{\Alph{section}\arabic{figure}}
\renewcommand{\theHtable}{\Alph{section}\arabic{table}}
\section{Project balances and bounds on the difference between schedules}
\label{app:refs}

\subsection{Project energy balances and wind reference}
\label{app:balances}
\tabref{tab:all_projects} reports two energy balances for each of the 28 repowering sites. The first three values in each row give the first-year losses before the first connection, during staged connection and on connected days, all relative to mature output adjusted for local winds. A negative value for connected days indicates generation above this benchmark. The 12- and 24-month net gains compare metered generation from both fleets with the estimated output of the old turbines under continued operation. At Handest Hede, for example, the replacements more than offset the retirement loss despite a substantial shortfall on connected days.

The two-year wind reference accounts for differences in wind conditions between the study and reference months. At farm \(p\), \(u_{pt}\) denotes the ERA5 wind speed in m\,s\(^{-1}\) at 100~m in hour \(t\). The normalized power curve \(g\) converts each wind speed to a fraction of rated power. Summing these fractions over the hours of month \(m\) in Coordinated Universal Time gives the wind potential \(W_{pm}\) in full-load hours,
\begin{equation}
 W_{pm}=\sum_{t\in m} g(u_{pt}),\qquad
 g(u)=
 \begin{cases}
 0, & u<3\ \text{or}\ u\geq 25,\\
 (u^3-3^3)/(U_r^3-3^3), & 3\leq u<U_r,\\
 1, & U_r\leq u<25.
 \end{cases}
 \label{eq:windpotential}
\end{equation}
All three curves use cut-in and cut-out speeds of 3 and 25~m\,s\(^{-1}\), respectively. The rated wind speed \(U_r\) is 12~m\,s\(^{-1}\) for the reference curve and 10 or 14~m\,s\(^{-1}\) for the alternatives.
\FloatBarrier
\begin{table}[!htbp]
\centering
\caption{Energy balances at 28 repowering sites (GWh). The last column gives output from replacements before the first retirement month, excluded from both balances. A dash indicates no earlier connection. At Tj{\o}rneby, the missing reading covers only January~31, 2014, the day before the accounting year began.}
\label{tab:all_projects}
\footnotesize\renewcommand{\arraystretch}{1.10}\setlength{\tabcolsep}{4pt}
\begin{tabular*}{\linewidth}{@{\extracolsep{\fill}}lrrrrrr@{}}
\toprule
Project & \multicolumn{3}{l}{First-year losses} & \multicolumn{2}{l}{Net gain} & \multicolumn{1}{l@{}}{New output}\\
\cmidrule(lr){2-4}\cmidrule(lr){5-6}\cmidrule(l){7-7}
& \multicolumn{1}{l}{Before first} & \multicolumn{1}{l}{During staged} & \multicolumn{1}{l}{On connected}
& \multicolumn{1}{l}{12 months} & \multicolumn{1}{l}{24 months} & \multicolumn{1}{l@{}}{Before month 1}\\[-2pt]
& \multicolumn{1}{l}{connection} & \multicolumn{1}{l}{connection} & \multicolumn{1}{l}{days} & & & \\
\midrule
\multicolumn{7}{@{}l@{}}{A. Gap of at least one full calendar month (14 projects)}\\
\cmidrule{1-7}
Døstrup Vest & 11.34 & 1.19 & $-0.42$ & 22.14 & 60.82 & --\\
Grimshavevej & 4.16 & 0.02 & $-0.09$ & 3.51 & 10.32 & --\\
Hanstholm Havn & 18.50 & 0.74 & $-2.79$ & 20.57 & 57.75 & --\\
Højstrup & 7.48 & 0.00 & 1.72 & 14.35 & 40.84 & --\\
Klim Fjordholme & 242.62 & 0.00 & 0.00 & $-43.66$ & 99.93 & --\\
Kragelund II & 1.93 & 0.00 & 0.20 & 5.18 & 12.61 & --\\
Krejbjerg & 29.40 & 0.56 & 4.16 & 7.81 & 34.04 & --\\
Ny Søby, Tåsinge & 2.09 & 0.16 & 0.86 & 0.93 & 5.30 & --\\
Nøjsomheds Odde & 29.88 & 8.73 & 12.58 & 15.21 & 83.83 & --\\
Rødby Fjord III & 34.33 & 4.88 & 20.62 & 33.01 & 120.54 & --\\
Saltø Gods & 9.67 & 0.15 & 3.29 & 22.50 & 52.88 & --\\
Skodsebølle & 13.96 & 0.11 & 5.01 & 10.74 & 41.53 & --\\
Thorsminde, Låsby & 9.81 & 1.61 & 1.27 & 13.46 & 41.55 & --\\
Ulvemose and Bækhede & 15.22 & 2.64 & $-0.73$ & 75.63 & 167.62 & --\\
\midrule
\multicolumn{7}{@{}l@{}}{B. Shorter gap or overlap (14 projects)}\\
\cmidrule{1-7}
Gammelstrup & 2.63 & 0.25 & 2.12 & 18.65 & 40.57 & --\\
Grønkærvej & 12.78 & 0.72 & 8.73 & 38.06 & 93.48 & --\\
Gårestrup & 9.39 & 0.12 & 2.42 & 34.25 & 73.07 & --\\
Handest Hede & 10.42 & 3.63 & 31.83 & 10.68 & 64.78 & --\\
Krogstrup & 4.75 & 0.07 & 2.98 & 36.73 & 74.52 & --\\
Svindbæk (Midtjyske Motorvej) & 0.00 & 0.00 & 28.94 & 33.29 & 98.99 & 4.097\\
Pårupvej, Assing & 1.60 & 0.10 & 0.56 & 13.48 & 26.90 & --\\
Rødby Fjord & 136.93 & 0.00 & 0.00 & $-7.57$ & 95.65 & --\\
Skovengen & 0.00 & 0.00 & 28.87 & 17.16 & 64.81 & 0.001\\
St. Røttinge & 1.58 & 0.16 & 5.91 & 29.11 & 59.30 & --\\
Tjørneby & 0.00 & 1.23 & 5.33 & 47.52 & 106.74 & Missing\\
Volder Mark & 17.66 & 2.61 & 7.33 & 47.63 & 111.25 & --\\
Åsted & 0.00 & 0.00 & 3.97 & 34.57 & 69.47 & 18.449\\
Ørslev & 0.00 & 0.00 & 0.18 & 43.40 & 90.99 & 7.678\\
\bottomrule
\end{tabular*}
\end{table}

\FloatBarrier

\subsection{Sharp bounds with a common hourly profile}
\label{app:tight}

Consider two allocations of export capacity at the same farm. As in \eqrefc{eq:meterbox}, both face the same recoverable power \(z_i\) in hour \(i\), bounded by available power \(q_i\). For increments of \(a\) and \(b\)~MW with \(a>b\geq0\), the larger increment can deliver at most \(\delta=a-b\)~MW more in any hour. Applying the hourly gain in \eqrefc{eq:priority} to \(z_i\) and summing over the month gives the energy advantage in MWh,
\begin{equation}
 \Delta(z)=\sum_i\left[\min(a,z_i)-\min(b,z_i)\right]
           =\sum_i\min\{\delta,(z_i-b)_+\}.
 \label{eq:hourlydifference}
\end{equation}
\begin{samepage}
The smaller increment can accommodate up to \(S=\sum_i\min(b,q_i)\)~MWh over the month. To meet the monthly minimum \(D_-\), at least \(F=[D_- - S]_+\)~MWh must therefore fall above \(b\). How much of this excess the larger increment can deliver depends on its distribution across hours. The available power above \(b\) is \(r_i=(q_i-b)_+\) in hour \(i\). Ordering the hours by decreasing \(r_i\), with \(n\) positive values, gives the minimum and maximum gains in MWh,
\begin{align}
 \underline{\Delta}&=\sum_{i=1}^n\min\left\{\delta,r_i,\left[F-\sum_{j<i}r_j\right]_+\right\},\label{eq:lowerdiff}\\
 \overline{\Delta}&=\max_{k\in\{0,\ldots,n\}}\min\left\{[D_+-kb]_+,\ \sum_{i=1}^k\min(\delta,r_i)\right\}.\label{eq:upperdiff}
\end{align}
\end{samepage}

The gain is smallest when the unavoidable excess \(F\) is concentrated in the hours with the most power available. Once the excess in an hour reaches \(\delta\), any further increase adds nothing to the gain. A profile that attains the lower bound in \eqrefc{eq:lowerdiff} assigns \(\min(D_-,S)\) within the common limits \(\min(b,q_i)\) and distributes \(F\) in decreasing order of \(r_i\), filling each hour before the next. The excess in the first \(k\) hours then totals \(\min\{F,\sum_{i=1}^{k}r_i\}\), the most that any \(k\) hours can accommodate. Since \(x\mapsto\min(\delta,x)\) is concave, this distribution minimizes the total gain~\cite{marshall2011}.

Spreading the excess across more hours can increase the gain, but recoverable power must first reach \(b\) in each of those hours. For \(k\) such hours, this uses \(kb\)~MWh of the monthly upper limit \(D_+\). The gain cannot exceed either the remaining energy or the sum of the \(k\) largest values of \(\min(\delta,r_i)\). Taking the largest feasible gain over \(k=0,\ldots,n\) gives the upper bound in \eqrefc{eq:upperdiff}. When the bound is positive, it is attainable by filling the \(k\) hours with the largest \(r_i\) to \(b\) and distributing the gain within their limits \(\min(\delta,r_i)\). Since \(\Delta\) is nondecreasing in each \(z_i\) and \(D_+\leq\sum_i q_i\), the monthly total can be increased to \(D_+\) within the remaining hourly limits without reducing the gain. A zero maximum means both schedules deliver the same energy under every feasible profile.

When \(a<b\), exchanging the increments reverses the order of the bounds and changes their signs. Equal increments give zero gain. For a fixed pair of schedules, the constraints apply independently across farms and months. The smallest attainable difference is therefore the sum of the monthly minima across all farms, and the largest is the sum of the maxima. With both schedules sharing the same hourly profile in each comparison, maximum regret is the largest advantage any of the finite set of alternatives can attain over the chosen schedule.

\setlength{\bibsep}{5pt plus 2pt minus 1pt}

\end{document}